\documentclass[a4paper,10pt]{article}

\usepackage{xr-hyper} 
\usepackage[pdftex]{color,graphicx,hyperref}
\usepackage{amsmath,amssymb,amsthm}
\usepackage[margin=1in]{geometry}
\usepackage{setspace}
\usepackage{booktabs}
\usepackage[font=scriptsize,labelfont=bf,labelsep=period]{caption}
\usepackage{subcaption}
\usepackage[T1]{fontenc}
\usepackage[affil-it]{authblk}

\usepackage{tabularx}
\usepackage{longtable}
\usepackage[table]{xcolor}
\usepackage{ragged2e}

\usepackage{array}
\newcolumntype{Y}{>{\raggedright\arraybackslash}X}

\usepackage[backend=biber,style=nature,url=false]{biblatex}
\DeclareSourcemap{\maps[datatype=bibtex]{%
  \map[overwrite]{\step[fieldsource=shortjournal]\step[fieldset=journaltitle,origfieldval]}%
  \map{\step[fieldset=language,null]\step[fieldset=issn,null]\step[fieldset=editor,null]}}}

\usepackage{multirow}

\title{A systematic map of binary-state dynamics on networks}

\author[1,*]{Javier Ureña-Carrión}
\author[1,2,3,*]{Gerardo Iñiguez}

\affil[1]{\small{Tampere Complexity Lab, Data Science Research Centre, Tampere University, FI-33720 Tampere, Finland}}
\affil[2]{\small{Complexity Science Hub, AT-1030 Vienna, Austria}}
\affil[3]{\small{Centro de Ciencias de la Complejidad, Universidad Nacional Autónoma de México, 04510 Ciudad de México, Mexico}}
\affil[*]{\small{Corresponding author email: javier.urenacarrion@tuni.fi, gerardo.iniguez@tuni.fi}}

\date{}

\begin{document}
\maketitle

\begin{abstract}
Spreading processes on networks, from epidemics and information transfer to voting dynamics, opinion formation, and social contagion, are commonly modelled by simple, binary rules dictating how a node moves between two states (e.g., susceptible and infected) given the states of their neighbours in the network. A handful of such mechanisms, including simple and complex contagion, voter-like imitation, majority rules and Ising-like alignment, underpin decades of research. Despite their ubiquity, these models are often studied in isolation, leaving most combinations of infection and recovery processes unexplored. As a result, it remains unclear how general the behaviour of a given mechanism is, and to what extent it is dictated by network structure, model parameters, or initial conditions. Here we use approximate master equations, high-accuracy approximations of binary-state dynamics on networks, to systematically explore a broad parameter space where eight archetypal mechanisms act as potential infection and recovery processes. Despite the heterogeneity of this space, we find robust trends. Infectivity is highly modulated by sparse, moderate and dense topological regimes where, e.g., simple contagion goes from the least to most infectious mechanism as connectivity increases. The infection parameter captures a substantial share of the variation in infectivity across competing recoveries, and most of it once the recovery mechanism is fixed. Each mechanism also displays characteristic transitions between extinction, mixed and fully infected states in time. These regularities suggest a typology of spreading mechanisms that is robust to the choice of competing recovery mechanism. Our results provide a reference map of the landscape of binary-state dynamics on networks, with direct implications for model design, parameter selection, and the statistical identification of spreading mechanisms in empirical data.
\end{abstract}

\section{Introduction}
\label{sec:intro}

Collective behaviour in complex networked systems can be understood as a large set of elements changing state under the influence of the elements they interact with. People pick up habits and behaviours from their friends~\cite{christakis_spread_2007,centola_spread_2010}, adopt products recommended by peers~\cite{bass_new_1969,aral_distinguishing_2009}, turn out to vote~\cite{bond_61-million-person_2012}, join protests~\cite{gonzalez-bailon_dynamics_2011}, and spread false news~\cite{vosoughi_spread_2018}. Banks default when their counterparties do~\cite{haldane_systemic_2011}, and species disappear when the species they depend on are gone~\cite{sole_complexity_2001}. Across domains of study, these dynamical processes might be captured by relatively simple binary-state models: a network of interactions, and a local rule stating when a node switches between two states (healthy or ill, inactive or active, holding one opinion or another) based on the states of their neighbours~\cite{barrat_dynamical_2008,castellano_statistical_2009,porter_dynamical_2016}. This minimal set of assumptions has made spreading processes on networks a widespread framework across epidemiology~\cite{pastor-satorras_epidemic_2015,kiss_mathematics_2017}, the social sciences~\cite{granovetter_threshold_1978,watts_simple_2002,starnini2025opinion} and complex systems research~\cite{vespignani_modelling_2012,newman_networks_2018}. Its central lesson is that macroscopic outcomes (such as epidemic outbreaks, social norm adoption, or global infrastructure failures) emerge from a subtle interplay between dynamical rules of node state change and the structure of interactions~\cite{watts_collective_1998,karsai_small_2011}. Dynamical rules that do not lead to global propagation in simple networks with binary links might lead to different outcomes once tie weights are considered~\cite{unicomb_threshold_2018}, when interactions span several layers~\cite{kivela_multilayer_2014,unicomb_reentrant_2019}, if contacts are bursty in time~\cite{holme_temporal_2012,unicomb_dynamics_2021}, when influence is group-based~\cite{battiston_networks_2020,iacopini_simplicial_2019}, or if the network rewires in response to the dynamics~\cite{iniguez_opinion_2009,berner_adaptive_2023}.

Models of dynamics on networks are fully determined by the rules with which a node changes state as a function of the states of their neighbours. In the simplest and most studied case of binary-state dynamics with interchangeable neighbours, these rules reduce to the transition rates $F_{k,m}$ and $R_{k,m}$ with which a node of degree $k$ and $m$ infected neighbours switches from state 0 to 1 (infection) and from 1 to 0 (recovery), respectively~\cite{gleeson_high-accuracy_2011,gleeson_binary-state_2013}. The functional forms of these rates amount to modelling assumptions for the dynamical process of interest. Epidemic models assume that each infected neighbour provides an independent infection opportunity while recovery is spontaneous~\cite{hethcote_mathematics_2000,pastor-satorras_epidemic_2015}. Voter models consider the linear imitation of a random neighbour~\cite{holley_ergodic_1975,sood_voter_2005}. Nonlinear voter, $q$-voter, and majority models introduce conformity to local majorities~\cite{de_oliveira_isotropic_1992,castellano_nonlinear_2009,schweitzer_nonlinear_2009,jedrzejewski_statistical_2019}. The Glauber dynamics of the Ising model aligns spins with their local field~\cite{glauber_time-dependent_1963,dorogovtsev_critical_2008}, and threshold models of social contagion require the reinforcement of a fraction or number of neighbours before adoption~\cite{granovetter_threshold_1978,watts_simple_2002,centola_complex_2007,karsai_local_2016}. Whether empirical spreading is better described by simple or complex contagion has been a long-standing debate~\cite{hodas_simple_2014,min_competing_2018,cencetti_distinguishing_2023,andres_distinguishing_2025,st-onge_nonlinear_2024}, and recent statistical approaches show that conceptually different mechanisms can be indistinguishable in large regions of parameter space~\cite{urena-carrion_statistical_2026}. Crucially, pairs of infection and recovery mechanisms are typically studied in isolation, without considering other mechanisms that might give rise to similar macroscopic behaviour. Yet real-world processes likely combine qualitatively different mechanisms for moving between dynamical states, and mixed models are known to display rich, even chaotic, behaviour~\cite{dodds_limited_2013}.

Attempts to understand dynamics on networks beyond single models have followed several routes. Statistical physics organises models into universality classes according to their symmetries and absorbing states~\cite{hinrichsen_non-equilibrium_2000,dornic_critical_2001,al_hammal_langevin_2005,vazquez_systems_2008}, while generalised models of contagion interpolate between simple and complex contagion through a small number of parameters~\cite{dodds_universal_2004,castellano_nonlinear_2009,st-onge_nonlinear_2024}. For broad families of continuous nonlinear dynamics, universal patterns of resilience, information flow and stability emerge from the interplay between network structure and a few dynamical exponents~\cite{barzel_universality_2013,gao_universal_2016,meena_emergent_2023}, and network dynamics can sometimes be predicted with little knowledge of the underlying interactions~\cite{prasse_predicting_2022}. On the inferential side, mechanisms and their parameters can be learned directly from data~\cite{brunton_discovering_2016,peixoto_network_2019,guimera_bayesian_2020,gao_autonomous_2022,peel_statistical_2022}, and spreading patterns have been compared systematically across simple and complex contagion models~\cite{cencetti_distinguishing_2023,contreras_infection_2024}. For binary-state dynamics, the formalism of approximate master equations (AMEs) shows that any process with interchangeable neighbours can be cast in terms of the rates $(F_{k,m},R_{k,m})$ and solved with high accuracy~\cite{gleeson_high-accuracy_2011,gleeson_binary-state_2013}. This flexible framework has been extended to multistate dynamics~\cite{fennell_multistate_2019}, as well as to weighted~\cite{unicomb_threshold_2018}, multiplex~\cite{unicomb_reentrant_2019}, and temporal~\cite{unicomb_dynamics_2021} networks. And yet, a systematic map of how archetypal spreading mechanisms behave when combined as competing infection and recovery processes, and of how their behaviour depends on parameters, network density and initial conditions, is still lacking.

Building such a map requires exploring a large, high-dimensional parameter space, where agent-based simulations are costly and affected by finite-size fluctuations and stochastic extinction. AMEs are a natural tool for this task~\cite{gleeson_high-accuracy_2011,gleeson_binary-state_2013,porter_dynamical_2016,starnini2025opinion}. AMEs track the fractions of susceptible and infected nodes in each class $(k,m)$ of degree and number of infected neighbours as a closed system of ordinary differential equations, valid in the limit of large, uncorrelated, configuration-model networks~\cite{newman_networks_2018}. They accurately capture the dynamics of a broad class of binary-state processes~\cite{gleeson_binary-state_2013,gleeson_accuracy_2012}, are hierarchically related to the coarser pair and mean-field approximations~\cite{vazquez_analytical_2008,gleeson_binary-state_2013,peralta_binary-state_2020}, and are fast to integrate and independent of system size. AMEs have been used to characterise the kinetics of social contagion with spontaneous adopters and immune nodes~\cite{ruan_kinetics_2015}, cascades on weighted, multiplex and bursty temporal networks~\cite{unicomb_threshold_2018,unicomb_reentrant_2019,unicomb_dynamics_2021}, opinion dynamics with algorithmic bias~\cite{peralta_effect_2021}, and, more recently, the asymptotic detectability of spreading mechanisms in model selection~\cite{urena-carrion_statistical_2026}.

Here, we systematically analyse the behaviour of competing spreading mechanisms on networks. We consider eight archetypal mechanisms commonly used in the literature, which act both as infection and recovery processes, with recoveries symmetric to infections ($R_{k,m}=F_{k,k-m}$). This defines a family of models that includes standard dynamics like the susceptible-infected-susceptible (SIS) model, as well as largely unexplored combinations such as threshold-driven infections with simple recoveries. Using AMEs, we explore a broad parameter space of mechanism combinations, parameters, network densities and initial conditions, and characterise the final infectivity, equilibrium times, and transitions between macroscopic states of each model. Despite the heterogeneity of this space, we identify robust trends. Simple contagion shifts from being the least to the most infectious mechanism as networks get denser, owing to an infection rate that is highly sensitive to network topology. The infection parameter captures a substantial share of the variation in infectivity across topologies and competing recoveries. Mechanisms also display characteristic equilibrium times and transitions between extinction, mixed, and fully infected states, suggesting a typology of spreading mechanisms that is robust to the choice of competing recovery mechanism. Our results provide a coarse-grained but comprehensive reference for the macroscopic behaviour of binary-state dynamics on networks, with direct applications in model design, parameter selection, and the inference of spreading mechanisms from empirical data.

\section{Results}
\label{sec:results}

\subsection{A broad model space of competing binary-state dynamics}
\label{sec:binary-states}

\begin{figure}
    \centering
    \includegraphics[width=0.95\textwidth]{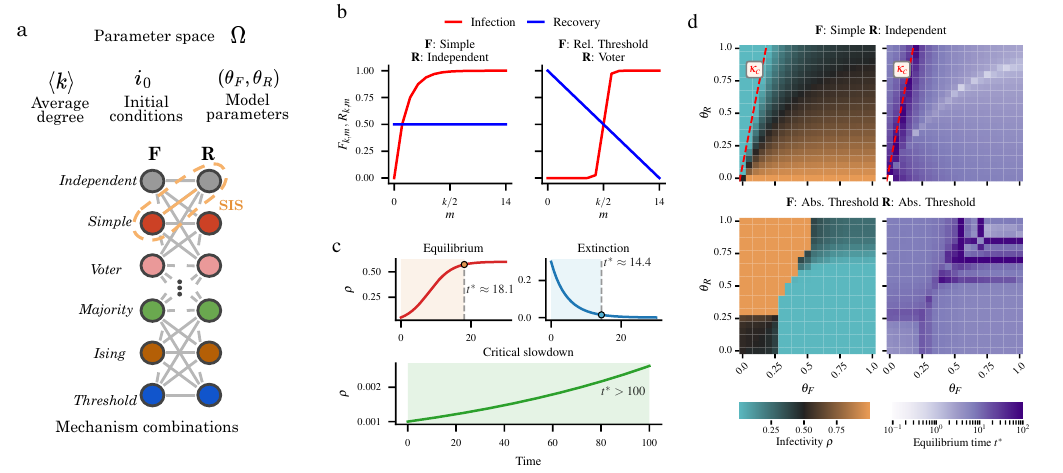}
    \caption{
    \textbf{A framework for analysing competing spreading mechanisms in binary-state dynamics}. \textbf{a)} The parameter space $\Omega$ contains all mechanism combinations as both infection and recovery processes (as an example, the SIS model corresponds to Simple infections and Independent recoveries), average degree $\langle k \rangle$, initial fraction of infected nodes $i_0$, and model parameters $\theta=(\theta_F, \theta_R)$. \textbf{b)} Each mechanism is characterised by functional forms capturing transition probabilities based on the number of infected neighbours $m$ and degree $k$. Infection $F_{k,m}$ and recovery $R_{k,m}$ probabilities are symmetric, $R_{k,m}=F_{k,k-m}$. \textbf{c)} Given a point $\omega \in \Omega$ we use AMEs to estimate the trajectory $\rho(t)$ and identify a final state. Trajectories approach a stationary state (a mixed equilibrium, or extinction of either state), which we identify within a small tolerance at the equilibrium time $t^*$; close to phase transitions, critical slowing down can push $t^*$ beyond the observation window. \textbf{d)} Final infectivity $\rho$ and equilibrium time $t^*$ vary across $\Omega$ with fixed $\langle k \rangle=5$. For an SIS process on an ER network (\textit{top}), the epidemic threshold $\theta_F/\theta_R=\kappa_c=1/\langle k \rangle$ separates the parameter regions where processes become extinct or reach a macroscopic balance. In contrast, for an Abs.~Threshold--Abs.~Threshold process with $i_0=0.3$ (\textit{bottom}), the parameter space is dominated by regions of complete extinction and complete infection, with smaller regions of mixed equilibrium.}
    \label{fig:1}
\end{figure}

In binary-state dynamics, a node $i\in\{1, \ldots, N\}$ in a network stochastically switches between two states $X_i(t)\in\{0, 1\}$ via either an infection process $0\rightarrow1$ or a recovery process $1\rightarrow0$ (Fig.~\ref{fig:1}). We focus on a general parameter space that incorporates two spreading mechanisms modelling competing infections $\mathbf{F}$ and recoveries $\mathbf{R}$, each with an associated parameter $\theta_F$ and $\theta_R$, respectively. For example, the common SIS model corresponds to `Simple' infections, where each infected neighbour provides an independent infection opportunity with rate $\theta_F$, and `Independent' recoveries, which occur with a constant rate $\theta_R$ regardless of the number of susceptible neighbours. We assume a fixed underlying network over which competing dynamics unfold, focusing on the paradigmatic Erdős–Rényi (ER) network with a Poissonian degree distribution parametrised by the average degree $\langle k \rangle$. Our complete parameter space $\Omega=(\mathbf F, \mathbf R, \theta_F, \theta_R, \langle k \rangle, i_0)$ also includes the initial fraction $i_0$ of randomly distributed infected nodes (Fig.~\ref{fig:1}a).

Network topology can fundamentally alter how a process spreads, since mechanisms induce different transition probabilities depending on degree $k$ and number of infected neighbours $m$. We refer to these functional forms as the infection ($F_{k,m}$) and recovery ($R_{k,m}$) transition rates, which define the mechanisms of interaction $\mathbf{F}=\{F_{k,m}\}$ and $\mathbf{R}=\{R_{k,m}\}$ (Fig.~\ref{fig:1}b and Table~\ref{tab:mechanisms}). Following the standard formulation of binary-state dynamics~\cite{gleeson_high-accuracy_2011,gleeson_binary-state_2013}, our core assumption is that spreading phenomena are captured by such rates, which depend only on $k$ and $m$. In our framework, nodes switch state as a function of the number of neighbours in the opposite state. We use the terms ``susceptible'' and ``infected'' out of convenience, since transitions are symmetric with respect to the two states: an infected node becomes susceptible as a function of its $k-m$ susceptible neighbours. In other words, the functional form of recoveries is symmetric with respect to the number of non-infected neighbours, $R_{k,m}=F_{k,k-m}$. This modular formulation allows us to explore a wide array of models that offer plausible explanations for empirical data. For example, instead of assuming that a process follows an SIS model, we separate the basic components of simple contagion in the susceptible-infected (SI) model, and explore whether recoveries follow an independent process as in the SIS model or a competing mechanism, such as another SI model~\cite{urena-carrion_statistical_2026}. Although we focus on the set of mechanisms in Table~\ref{tab:mechanisms}, which account for wide classes of spreading models, our framework allows for any other mechanism stated in terms of $(k,m)$ classes. Given a dynamical process in point $\omega \in \Omega$ of the parameter space, we can broadly expect three forms of macroscopic behaviour (Fig.~\ref{fig:1}c): a macroscopic equilibrium where a constant fraction $\varphi$ of nodes is infected (a mixed state), or absorbing states where the whole network is in state 0 (extinction) or 1 (complete infection). Strictly, such stationary states are approached only asymptotically, so we denote by $t^*$ the equilibrium time after which the infected fraction stays within a small tolerance of its final value (see Materials and Methods). Close to phase transitions between macroscopic states, relaxation can become arbitrarily slow (critical slowing down), and equilibrium times grow without bound~\cite{hinrichsen_non-equilibrium_2000,dorogovtsev_critical_2008}.

For any given model $(\mathbf{F}, \mathbf{R})$, the parameter space $\Omega|\mathbf{F}, \mathbf{R}$ is continuous. We use AMEs to obtain a coarse-grained description of $\Omega$ and to characterise broad trends associated to mechanisms, topologies, model parameters $\theta$ and initial conditions. AMEs are high-accuracy approximations of binary-state dynamics based on the same topological $(k,m)$ classes, which track the fractions of susceptible and infected nodes in each class as a closed system of differential equations (see Materials and Methods). For each point $\omega$ in a discretised grid of $\Omega$ (13 values for each of $\theta_F$, $\theta_R$ and $i_0$, 18 values of $\langle k \rangle$, and 64 mechanism combinations, i.e., over $2.5$ million AME integrations; see SI Table~\ref{tab:amesetup}), we integrate the AMEs up to a maximum observation period $t_{\text{max}}=100$, and record the final fraction of infected nodes $\rho$ and the equilibrium time $t^*$, defined as the time after which $\rho$ ceases to change beyond a small tolerance. This approach does not identify critical phenomena directly, and equilibrium times are capped at $t_{\text{max}}$, but it captures the overall behaviour of each model over a large phase space at a fraction of the cost of numerical simulations.

On ER networks, the epidemic threshold where Simple infections with Independent recoveries go from extinction to a positive equilibrium, a transition of the form $(0, \varphi)$, occurs, within the pair approximation and AMEs, when the effective infection rate $\theta_F/\theta_R$ equals $\kappa_c = \langle k \rangle/(\langle k^2 \rangle - \langle k \rangle) = 1/\langle k \rangle$~\cite{gleeson_binary-state_2013,pastor-satorras_epidemic_2015}. Figure~\ref{fig:1}d visualises the epidemic threshold in the $(\theta_F, \theta_R)$ phase space for a fixed topology, illustrating how the shift from extinction to mixed-state equilibria is accompanied by critical slowing down in a neighbourhood around the threshold. Although slower convergence is common at phase transitions, novel model combinations may display different behaviour. An Abs.~Threshold--Abs.~Threshold model, for instance, displays transitions of the forms $(0, \varphi)$, $(\varphi, 1)$ and $(0, 1)$. Although some of these transitions involve critical slowing down, longer equilibrium times also occur in regions in equilibrium (Fig.~\ref{fig:1}d, bottom). Criticality can also be topological. On ER networks, the percolation threshold $\langle k \rangle = 1$ marks the structural transition between a broadly disconnected network and the emergence of a giant connected component (GCC). We examine $\langle k \rangle$ values that go from below the percolation threshold to a denser network regime $\langle k \rangle_{\mathrm{max}}=34$. Although networks are largely disconnected below the percolation threshold, they include finite connected components, which is why we start at $\langle k \rangle = 0.5$. Following the resulting changes in behaviour, we group average degrees into sparse ($\langle k \rangle \leq 1.5$), moderate ($1.75 \leq \langle k \rangle \leq 8$) and dense ($\langle k \rangle \geq 10$) topological regimes (SI Table~\ref{tab:amesetup}).

In what follows, we characterise how competing mechanisms behave over this large phase space. By focusing on coarse-grained descriptions of macroscopic dynamics, we aim to capture the general behaviour to be expected when combining mechanisms on a given topology, rather than attempting to specify the precise nature of phase transitions in the dynamics. As our parameter space involves a large number of model combinations and parameters, we focus in the main text on representative mechanisms and topological regimes that illustrate the primary dynamical patterns, while providing complete results for all models in the Supplementary Information (SI). In particular, as our formulation of the Majority mechanism is governed by a noise parameter, we find that across most parameter aggregations its macroscopic behaviour closely mirrors that of the Independent model.

\begin{table}[t]
\centering
\footnotesize
\begin{tabular}{llll}
\toprule
Mechanism $\mathbf F, \mathbf R$ & Parameter $\theta_F, \theta_R$ & Infection $F_{k,m}(\theta_F)$ & Recovery $R_{k,m}(\theta_R)$ \\
\midrule
Independent & $r$ & $r$ & $r$ \\
Simple & $d$ & $1-(1-d)^m$ & $1-(1-d)^{k-m}$ \\
Voter & $\gamma$ & $(m/k)^\gamma$ & $((k-m)/k)^\gamma$ \\
Ising (Low/High) & $J$ (fixed $\beta$) & $\Phi(-2J\beta(k-2m))$ & $\Phi(-2J\beta(2m-k))$ \\
Rel. Threshold & $h$ (fixed $\alpha$) & $\Phi(-\alpha(m/k-h))$ & $\Phi(-\alpha((k-m)/k-h))$ \\
Abs. Threshold & $h$ (fixed $\alpha$) & $\Phi(-\alpha(k-mh))$ & $\Phi(-\alpha(k-(k-m)h))$ \\
Majority & $q$ (fixed $\alpha$) & $(1-2q)\Phi(-\alpha(2m-k))+q$ & $(1-2q)\Phi(-\alpha(k-2m))+q$ \\
\bottomrule
\end{tabular}
\caption{\textbf{Mechanisms of infection and recovery in binary-state dynamics on networks.} Each mechanism depends on a single parameter ($\theta_F$ or $\theta_R$), node degree $k$ and number of infected neighbours $m$, with $R_{k,m}=F_{k,k-m}$. The sigmoid $\Phi(x)=\{1+e^x\}^{-1}$ used for the Threshold and Majority mechanisms has a fixed steep slope $\alpha=50$ instead of a step function to ensure differentiability~\cite{urena-carrion_statistical_2026}. For the Ising mechanism the slope is set by $J\beta$. The Ising mechanism is split into Low/High temperature variants (fixed $\beta=1, 1/10$), giving eight mechanisms in total. The Voter exponent $\gamma>1$ corresponds to a nonlinear voter model~\cite{castellano_nonlinear_2009,schweitzer_nonlinear_2009}. Parameter ranges are listed in SI Table~\ref{tab:amesetup}.}
\label{tab:mechanisms}
\end{table}

\subsection{Topological regimes characterise infection rates}
\label{sec:infectivity}
\begin{figure}[t]
    \centering
    \includegraphics[width=0.95\textwidth]{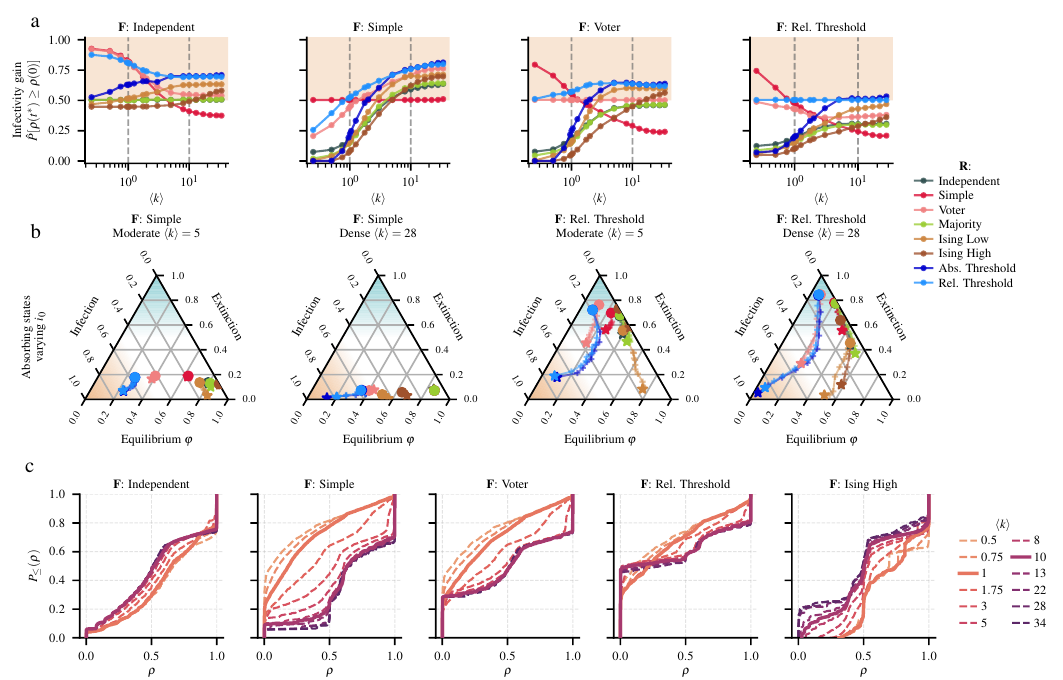}
    \caption{
    \textbf{The infectivity of competing spreading mechanisms varies over topological regimes.} \textbf{a)} Estimated probability $\hat{P}$ that a spreading mechanism increases its initial infectivity, $\rho(t^*)\geq\rho(0)$, as a function of network average degree $\langle k \rangle$. Each panel corresponds to an infection mechanism $\mathbf F$, and lines to competing recovery mechanisms $\mathbf R$. A mechanism is more infectious if it falls on the shaded region ($\geq 0.5$). Self-pairings ($\mathbf F=\mathbf R$) lie at $\hat{P}=0.5$ by the symmetry between states 0 and 1. Gained infectivity varies significantly between topological regimes: at $\langle k \rangle=1$ a giant connected component emerges, below which networks are fragmented into small components; beyond $\langle k \rangle=10$ infectivity changes slowly. \textbf{b)} Ternary plots of the fraction of final states in extinction ($\rho=0$), complete infection ($\rho=1$), or a mixed equilibrium $\varphi$, for varying recovery mechanisms (colours) and initial conditions (lines). Shaded gradients depict regions prone to infection/extinction. First (last) two columns depict Simple (Rel.~Threshold) infections for moderately dense ($\langle k \rangle = 5$) and dense networks ($\langle k \rangle = 28$). The final states of Simple infections vary more with topological regime than with initial conditions. Rel.~Threshold infections are sensitive to $i_0$, particularly in dense networks.  \textbf{c)} Cumulative distribution $P_{\leq}(\rho)$ of the final infected fraction for varying $\langle k \rangle$ (colours), aggregating over recovery mechanisms, $\theta$ and $i_0$. Beyond $\langle k \rangle=10$, the distributions $P_{\leq}(\rho)$ of each mechanism largely coincide across $\langle k \rangle$.}
    \label{fig:2}
\end{figure}

We track changes in the macroscopic states of infection mechanisms $\mathbf{F}$ for different competing recoveries $\mathbf{R}$, aggregating over parameter values. As a first measure of infectivity, we assess how likely a mechanism is to end with an infected fraction higher than its initial condition. Figure~\ref{fig:2}a shows the infectivity gain $\hat{P}[\rho(t^*) \geq \rho(0)]$, an estimate of the relative number of times when the equilibrium state is higher than the initial state, varying as a function of average degree $\langle k \rangle$ while aggregating over model parameters and initial conditions. We find that broad topological regimes characterise the infectivity rates across mechanisms. The sharpest shifts occur near the percolation threshold ($\langle k \rangle = 1$), where the network transitions from a disconnected structure into a connected, yet sparse, regime. Below it, a large fraction $P_0=e^{-\langle k \rangle}$ of nodes is isolated (61\% at $\langle k \rangle=0.5$). For these nodes, transitions driven by neighbours vanish (e.g., $F_{0,0}=0$ for Simple infections) while spontaneous ones persist, which largely shapes infectivity in the sparse regime. Infectivity rates continue to shift in the moderate regime ($1.75 \leq \langle k \rangle \leq 8$). However, in dense networks ($\langle k \rangle \geq 10$) infectivity rates either stabilise, or change slowly. Within every regime, the curves of each infection mechanism are also shaped by the competing recovery mechanism $\mathbf{R}$. Simple infections are the most sensitive to network connectivity, shifting across the moderate regime from among the least infectious processes in sparse networks to the most infectious in dense networks. Independent and Majority infections remain comparatively infectious across all levels of network density (SI Fig.~\ref{fig:infectiousness}), whereas Threshold mechanisms are among the least infectious in every topological regime.

We characterise the interaction of infection and recovery mechanisms using a ternary $(0, \varphi, 1)$ of macroscopic states, consisting of extinction ($0$), a mixed equilibrium ($\varphi$), or complete infection ($1$). Because AMEs are continuous approximations, we classify steady states within a small tolerance $\epsilon = 10^{-4}$ of the boundaries ($\rho \leq \epsilon$ as extinction $0$, $\rho \geq 1 - \epsilon$ as complete infection $1$, and otherwise as a mixed equilibrium $\varphi$). Ternary plots in Fig.~\ref{fig:2}b illustrate the fraction of these three macroscopic states across different recovery mechanisms $\mathbf{R}$ and initial conditions $i_0$ (aggregating over model parameters $\theta$), comparing Simple and Relative Threshold contagion in both the moderate ($\langle k \rangle = 5$) and dense ($\langle k \rangle = 28$) regimes. For Simple infections, the curves remain largely insensitive to the initial condition $i_0$ in both regimes and are predominantly located in mixed equilibrium states $\varphi$. Increasing connectivity from the moderate to the dense regime shifts these distributions systematically away from extinction toward more infected states. In contrast, Threshold contagion is not only less infectious overall for all recovery mechanisms, but is also strongly governed by initial conditions, with curves spanning wide paths across the simplex as $i_0$ varies, especially when paired with threshold-based recovery, an effect that intensifies in dense networks (ternary plots for all mechanisms with $\langle k \rangle=1,5,28$ in SI Fig.~\ref{fig:ternary}).

\begin{figure}
    \centering
    \includegraphics[width=0.8\linewidth]{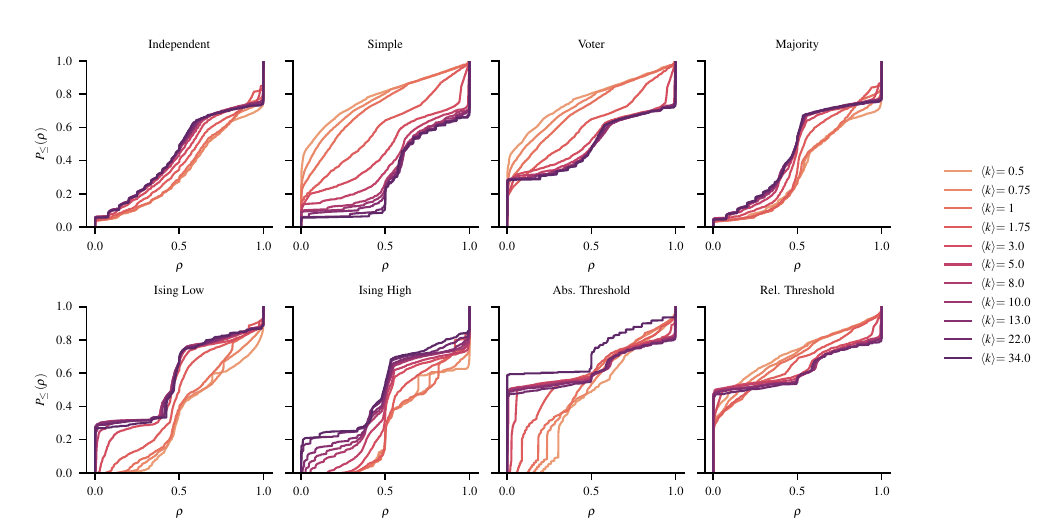}
    \includegraphics[width=0.8\linewidth]{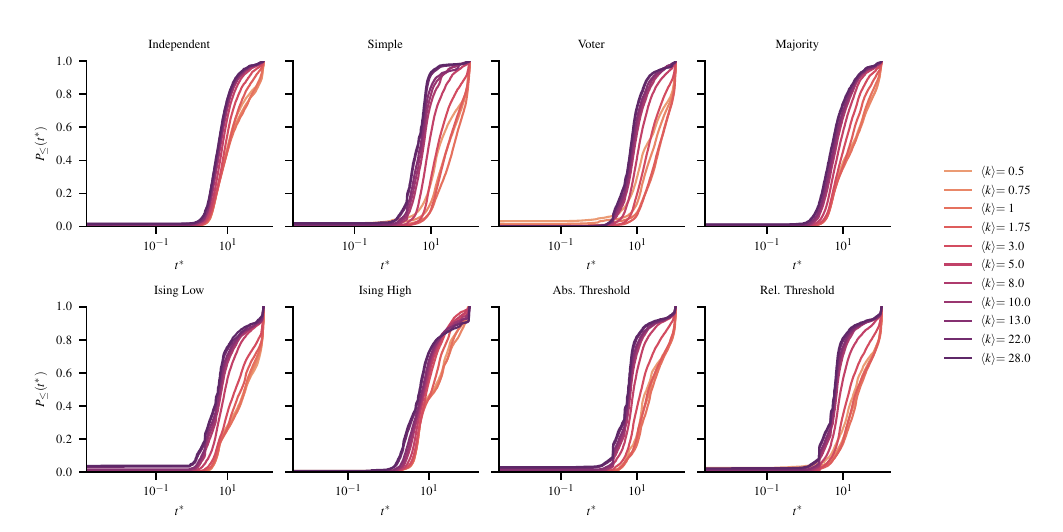}
    
    \caption{Cumulative distributions for (\textit{top rows}) final infected fractions $\rho$ and (\textit{bottom rows}) equilibrium times $t^*$, coloured by $\langle k \rangle$ and aggregated over recovery mechanisms, parameters and initial conditions.}
    \label{fig:cumulative}
\end{figure}

We also visualise the distribution of final states using the cumulative probability $P_{\leq}(\rho)$ of the final infected fraction across varying network densities, aggregating over recovery mechanisms, model parameters, and initial conditions (Fig.~\ref{fig:2}c). Steep rises in $P_{\leq}(\rho)$ correspond to common values of $\rho$, whereas flat regions reflect ranges of uncommon outcomes. 
Across most mechanisms, the largest distributional shifts occur across the sparse and moderate regimes ($\langle k \rangle \leq 8$), whereas distributions in the dense regime ($\langle k \rangle \geq 10$) collapse onto a nearly invariant profile as structural effects saturate. Independent infections remain largely insensitive across all three regimes: values $\rho \lesssim 0.6$ are spread roughly evenly, larger mixed densities are uncommon, and approximately $30\%$ of the probability mass lies in the fully infected state. In contrast, Simple infections exhibit strong topological dependence, shifting toward higher $\rho$ across the sparse-to-moderate transition, and converging in the dense regime, where outcomes predominantly exceed $\rho = 0.5$ and mixed states concentrate within $\rho \in [0.5, 0.7]$. For dense networks, all mechanisms display a step at $\rho = 1$, showing that complete infection can occur for every mechanism, while Voter, Threshold, and low-temperature Ising dynamics commonly accumulate probability mass at extinction ($\rho = 0$) across topologies. Finally, both low- and high-temperature Ising mechanisms concentrate mixed states around $\rho \approx 0.5$ across regimes. See SI Fig.~\ref{fig:cumulative} for the cumulative distributions of $\rho$ and of equilibrium times $t^*$ across all mechanisms.

\subsection{Infection parameters capture global trends within topological regimes}
\label{sec:parameters}

\begin{figure}
    \centering
    \includegraphics[width=0.98\linewidth]{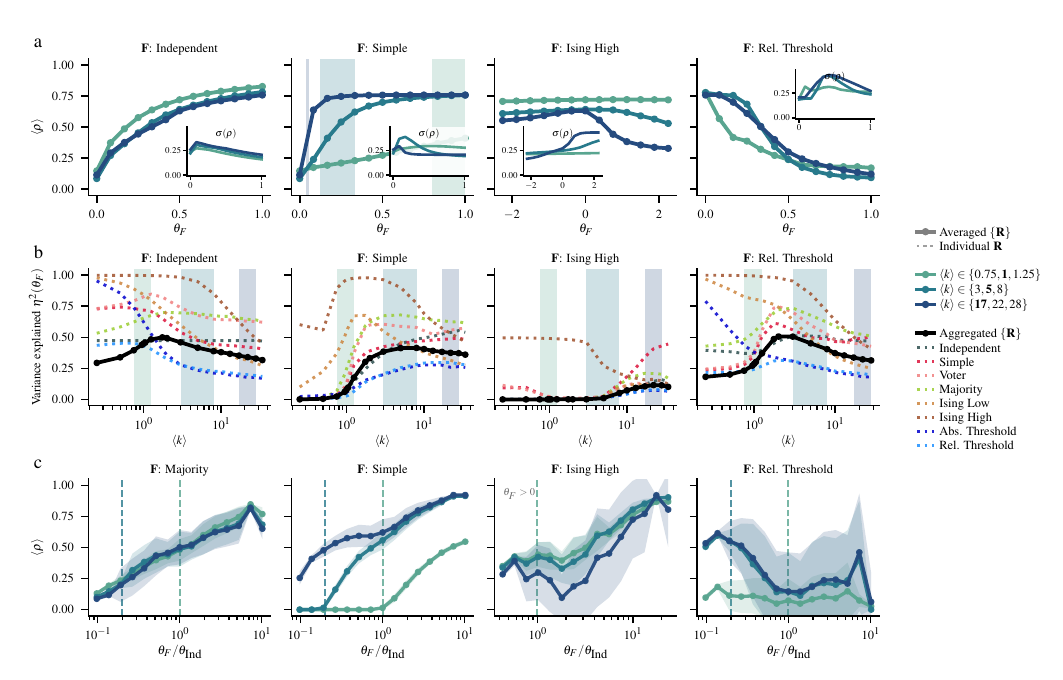}
    \caption{\textbf{Mechanism parameters capture broad infectivity trends}. \textbf{a)} Average infected fraction $\langle \rho \rangle$ as a function of the infection parameter $\theta_F$ for four infection mechanisms $\mathbf F$, aggregated over recovery mechanisms $\mathbf{R}$, parameters $\theta_R$, and initial conditions $i_0$. Insets show the corresponding standard deviation $\sigma(\rho)$ across $\theta_F$. \textbf{b)} Variance $\eta^2(\theta_F)$ explained by $\theta_F$ when using the behaviour aggregated over all recovery mechanisms (black solid line) and for individual recovery mechanisms (dashed, coloured lines). Network topology has a large effect on sparse and moderate networks, yet $\eta^2$ decreases slowly for dense networks. \textbf{c)} Infectivity as a function of parameter ratios $\theta_F/\theta_R$ for Independent recoveries. Shaded regions depict one standard deviation, vertical dashed lines mark the SIS epidemic threshold $1/\langle k \rangle$.}
    \label{fig:3}
\end{figure}

Beyond network structure, mechanism parameters $\theta = (\theta_F, \theta_R)$ establish the local rules of contagion by tuning transmission rates via thresholds or sensitivity to infected neighbours. We evaluate how the infection parameter $\theta_F$ shapes the average infectivity $\langle \rho \rangle$ while accounting for sparse, moderate and dense topological regimes, but aggregating over recovery mechanisms $\mathbf{R}$, recovery parameters $\theta_R$, and initial conditions $i_0$ (Fig.~\ref{fig:3}a). Infection parameters $\theta_F$ induce characteristic global infectivity patterns for their respective mechanisms. The influence of topological regimes is mechanism-dependent: Simple infections are particularly sensitive to shifts in average degree $\langle k \rangle$, with higher variability $\sigma(\rho)$ around values associated to the SIS epidemic threshold. For most other mechanisms the averaged responses of the moderate and dense regimes closely coincide. In particular, Independent infections have little sensitivity to topological regimes, and display a common increasing trend as a function of their infection parameter $\theta_F$, with decreasing standard deviation. For Threshold mechanisms, low thresholds create broad opportunities for infection and high overall infectivity, yet drop at moderately high thresholds ($\theta_F \approx 0.3$). On average, a simple majority threshold ($\theta_F = 0.5$) yields a moderate infectivity of $\langle \rho \rangle \approx 0.25$, although variability in $\rho$ is also largest at these values. 

We estimate the amount of variation in $\rho$ that can be attributed to changes in $\theta_F$ via the variance explained $\eta^2(\theta_F \mid \langle k \rangle)$, conditioned on network density. Defined as $\eta^2(\theta_F \mid \langle k \rangle) = 1 - \mathbb{E}_{\theta_F}[\mathrm{Var}(\rho \mid \theta_F, \langle k \rangle)] / \mathrm{Var}(\rho \mid \langle k \rangle) \in [0, 1]$, this measure captures the fraction of total variance in $\rho$ at fixed $\langle k \rangle$ accounted for by the conditional mean response $\langle \rho |\theta_F\rangle$, thus attributing the remaining variance to the competing recovery mechanism $\mathbf{R}$, recovery parameter $\theta_R$, and initial condition $i_0$. Across all models, the goodness of fit of $\theta_F$ undergoes a qualitative transition between the sparse and moderate regimes (Fig.~\ref{fig:3}b). Although the overall magnitude of $\eta^2(\theta_F \mid \langle k \rangle)$ is mechanism-dependent, most models follow a consistent progression across topological regimes: the aggregated variance explained peaks in the moderate regime before undergoing a slow decline in denser networks. Aggregated across recovery mechanisms, $\theta_F$ explains the largest share of variance in Independent, Simple, and Threshold models ($40$--$50\%$), a moderate share in Voter and Majority models (up to $25\%$), and less than $20\%$ in Ising models. Despite these aggregate trends, conditioning on individual recovery mechanisms $\mathbf{R}$ reveals that $\theta_F$ can achieve high explanatory power across nearly all infection processes (except high-temperature Ising; see SI Fig.~\ref{fig:goodness_fit_thetaf} for all mechanisms). These recovery-specific curves still vary to some extent in the dense regime.

To assess the extent to which macroscopic outcomes are captured by an effective transmission-to-recovery ratio, as it occurs with SIS dynamics, we fix $\mathbf{R}$ to Independent, with recovery parameter $\theta_{\textrm{Ind}}$, and evaluate the average infectivity $\langle \rho \rangle$ as a function of binned parameter ratios $\theta_F / \theta_{\textrm{Ind}}$ (Fig.~\ref{fig:3}c). The Majority mechanism largely mirrors the baseline Independent behaviour, increasing gradually with $\theta_F / \theta_{\textrm{Ind}}$ with little effect of network density. Simple infections follow the classical SIS epidemic curve, where infectivity remains near zero below the epidemic threshold $\theta_F / \theta_{\textrm{Ind}} = 1/\langle k \rangle$ and rises monotonically beyond it. Curves are shifted by $\langle k \rangle$ because, close to threshold, SIS dynamics depend approximately only on the reproduction ratio $\langle k \rangle \theta_F / \theta_{\textrm{Ind}}$ and converge to a unique steady state independent of initial conditions~\cite{pastor-satorras_epidemic_2015}. Threshold contagion breaks this ratio invariance, producing substantially larger variability around the binned trends. For the high-temperature Ising model ($\theta_F > 0$), $\langle \rho \rangle$ grows consistently with $\theta_F / \theta_{\textrm{Ind}}$, yet displays wide fluctuations.

\subsection{Mechanisms display characteristic state transitions in time}
\label{sec:time_transitions}

\begin{figure}[t]
    \centering
    \includegraphics[width=0.99\textwidth]{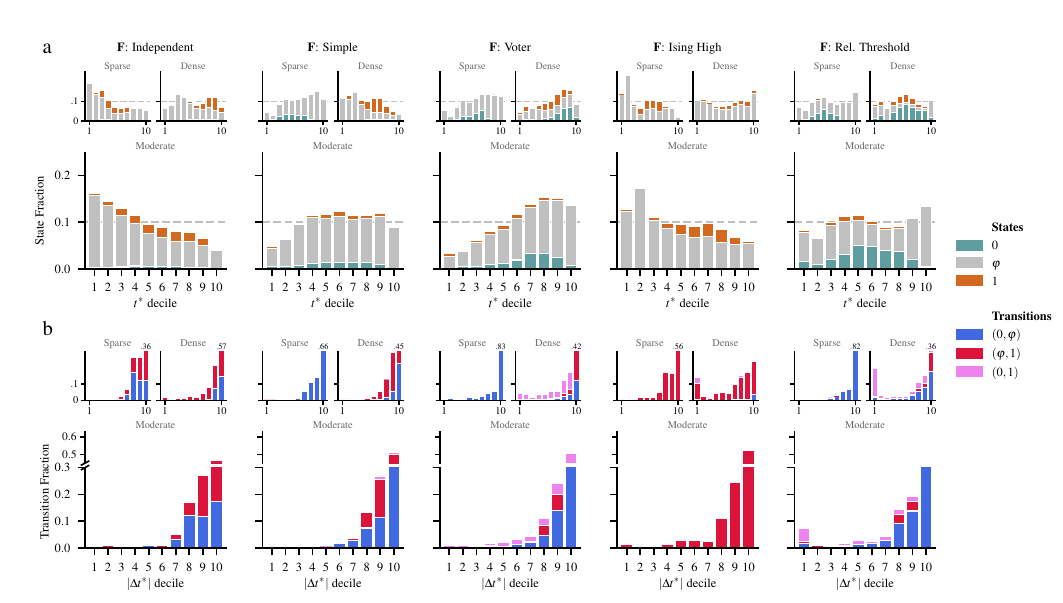}
    \caption{\textbf{Temporal signatures of spreading mechanisms within topological regimes.} \textbf{a)} Coarse-grained fraction of parameter configurations resulting in (colours) extinction (0), mixed ($\varphi$), or complete infection (1) final states, distributed across deciles of the equilibrium time $t^*$ (computed using all equilibrium times for a fixed $\langle k \rangle$). For each $\mathbf{F}$, we depict three subplots for the sparse, moderate and dense topological regimes. Mechanisms commonly display characteristic equilibrium speeds when compared to other mechanisms (e.g., Independent reaches equilibrium in the early deciles, Voter in the late ones). \textbf{b)} Fraction of macroscopic state transitions $(0, \varphi)$, $(\varphi,1)$ and $(0,1)$ induced by adjacent shifts in model parameter space $(\theta_F, \theta_R)$, binned by deciles of the induced change in equilibrium time $|\Delta t^*|$. Transitions involving mixed states $\varphi$ are associated with large temporal shifts across mechanisms. Switch transitions $(0,1)$ are mechanism-dependent and more common in denser networks. All eight mechanisms are shown in SI Figs.~\ref{fig:states_deciles_all} and \ref{fig:transitions_deciles_all}.}
    \label{fig:4}
\end{figure}

\begin{figure}[h]
    \centering
    \includegraphics[width=0.9\linewidth]{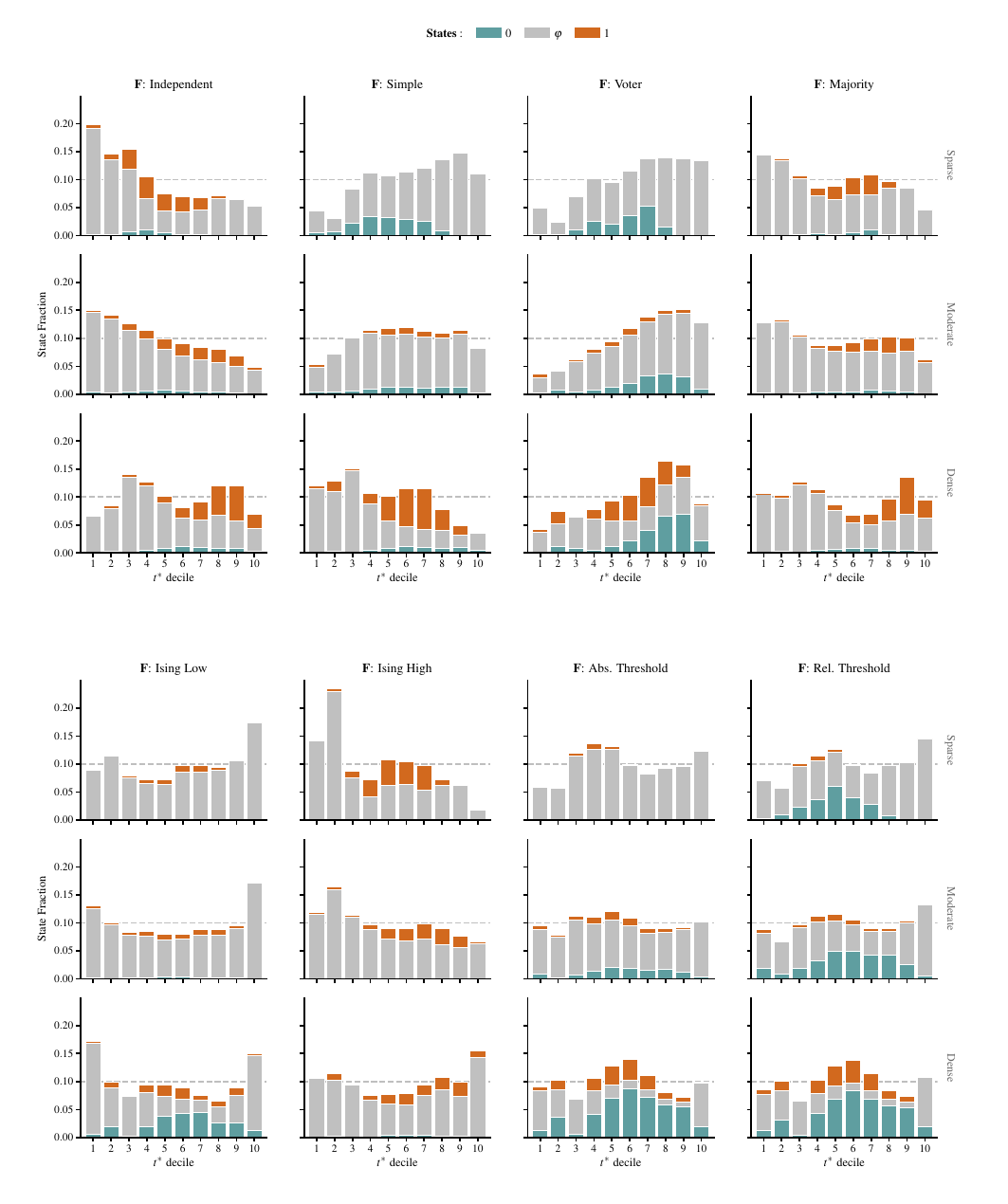}
    \caption{Fraction of final states (extinction 0, mixed $\varphi$, complete infection 1) as a function of deciles of the equilibrium time $t^*$ (computed over all mechanisms at fixed $\langle k\rangle$), for all eight infection mechanisms. Full version of Fig.~4a in the main text.}
    \label{fig:states_deciles_all}
\end{figure}

We finally show that mechanisms display characteristic temporal behaviour, with equilibrium times and state transitions following regime-dependent patterns (Fig.~\ref{fig:4}). To assess the relative speed of mechanisms, we depict deciles of equilibrium times based on the distribution of $t^*$ over all mechanisms at fixed $\langle k \rangle$. This way, relatively faster mechanisms place higher mass on the earlier deciles, and slower mechanisms on the latter ones. For capped equilibrium times $t_{\mathrm{max}}$, concentrating mass on the last decile may suggest a large number of unobserved heavy-tailed equilibrium times. Figure~\ref{fig:4}a shows that mechanisms exhibit distinct speed profiles, by depicting the relative speed of five mechanisms on the sparse, moderate and dense topological regimes, coloured by the macroscopic state. Independent and high-temperature Ising mechanisms converge fast in sparse and moderate networks, yet display bimodal speeds in dense regimes, including a tail for Ising. Majority infections are fast in sparse networks and bimodal otherwise (SI Fig.~\ref{fig:states_deciles_all}). Simple contagion displays the opposite topological trend, being slow in sparse networks, and reaches steady states rapidly in dense networks. Voter dynamics remain slow in sparse networks and become consistently very slow across moderate and dense topologies, concentrating heavily in the upper deciles. Finally, Threshold mechanisms and low-temperature Ising dynamics occupy mid-range deciles, yet display a heavy tail across most regimes. Across mechanisms, absorbing final states (extinction or complete infection) are rare among the fastest configurations and become common from the third decile onwards.

Changes of macroscopic state across parameter space are the coarse-grained signature of nonequilibrium phase transitions, with the infected fraction $\rho$ as order parameter. When infections (recoveries) require at least one infected (susceptible) neighbour, $F_{k,0}=0$ ($R_{k,k}=0$), extinction (complete infection) is an absorbing state that the dynamics cannot leave once reached~\cite{hinrichsen_non-equilibrium_2000}. This holds exactly for Simple and Voter rules, and approximately for steep thresholds and low-temperature Ising rules, whereas Independent, Majority ($q>0$) and high-temperature Ising rules allow spontaneous transitions, so that the corresponding states are only reached within our tolerance $\epsilon$. The paradigmatic example is the SIS epidemic threshold, the network counterpart of the absorbing-state transition of the contact process in the directed percolation universality class, which displays mean-field exponents on networks with finite degree fluctuations such as ER graphs~\cite{hinrichsen_non-equilibrium_2000,dorogovtsev_critical_2008,pastor-satorras_epidemic_2015}. This transition is continuous (second order): above the threshold, the stationary prevalence grows as $\varphi \sim \kappa-\kappa_c$, with $\kappa=\theta_F/\theta_R$. On both sides of the transition, the relaxation time diverges as $\tau \sim |\kappa-\kappa_c|^{-1}$ (critical slowing down). At the exact threshold, the prevalence decays algebraically, $\rho(t) \sim t^{-1}$. Our equilibrium times inherit this divergence, since an exponential relaxation reaches the tolerance after $t^* \simeq \tau \ln(|\rho(0)-\rho|/\epsilon)$, and exceeds $t_{\max}$ close to $\kappa_c$. Phase transitions can also be discontinuous (first order), with a jump in $\rho$ and a bistable region where the final state depends on the initial condition, as in complex contagion with a critical mass~\cite{dodds_universal_2004,janssen_generalized_2004,iacopini_simplicial_2019}, or in ordering dynamics with two symmetric absorbing states~\cite{dornic_critical_2001,vazquez_systems_2008,castellano_nonlinear_2009}. In that case, slowing down is not generic: relaxation becomes slow close to the spinodal (saddle-node) points bounding the bistable region~\cite{scheffer_early-warning_2009}, or for initial conditions close to the separatrix between basins of attraction, but not at the jump itself.

Within our coarse-grained framework, we test whether these signatures appear broadly across mechanisms. For every pair of adjacent parameter points, say $(\theta_F^{i}, \theta_R^{j})$ and $(\theta_F^{i+1}, \theta_R^{j})$, we classify changes of final state into three types: \emph{outbreak} transitions $(0,\varphi)$ between extinction and a mixed state, \emph{dominance} transitions $(\varphi, 1)$ between a mixed state and complete infection, and \emph{switch} transitions $(0,1)$ between opposite absorbing states. Outbreak and dominance are mirror images under the symmetry of our model space: swapping mechanisms, $(\mathbf F,\mathbf R)\to(\mathbf R,\mathbf F)$, maps $\rho \to 1-\rho$, so the SIS threshold is an outbreak for Simple infections with Independent recoveries, and a dominance transition for Independent infections with Simple recoveries. Transitions involving a mixed state are thus compatible with continuous absorbing-state transitions, whereas switches between opposite absorbing states are discontinuous at the resolution of our grid and signal bistability. This identification is only indicative, since a discrete grid cannot resolve the order of a transition: a discontinuous jump from extinction to a large mixed state, for instance, also registers as $(0,\varphi)$. We also do not account for directionality, treating $0\rightarrow\varphi$ and $\varphi \rightarrow 0$ as equivalent, since parameters can act nonmonotonically (as does the sign of $J$ in Ising rules).

\begin{figure}
    \centering
    \includegraphics[width=0.99\linewidth]{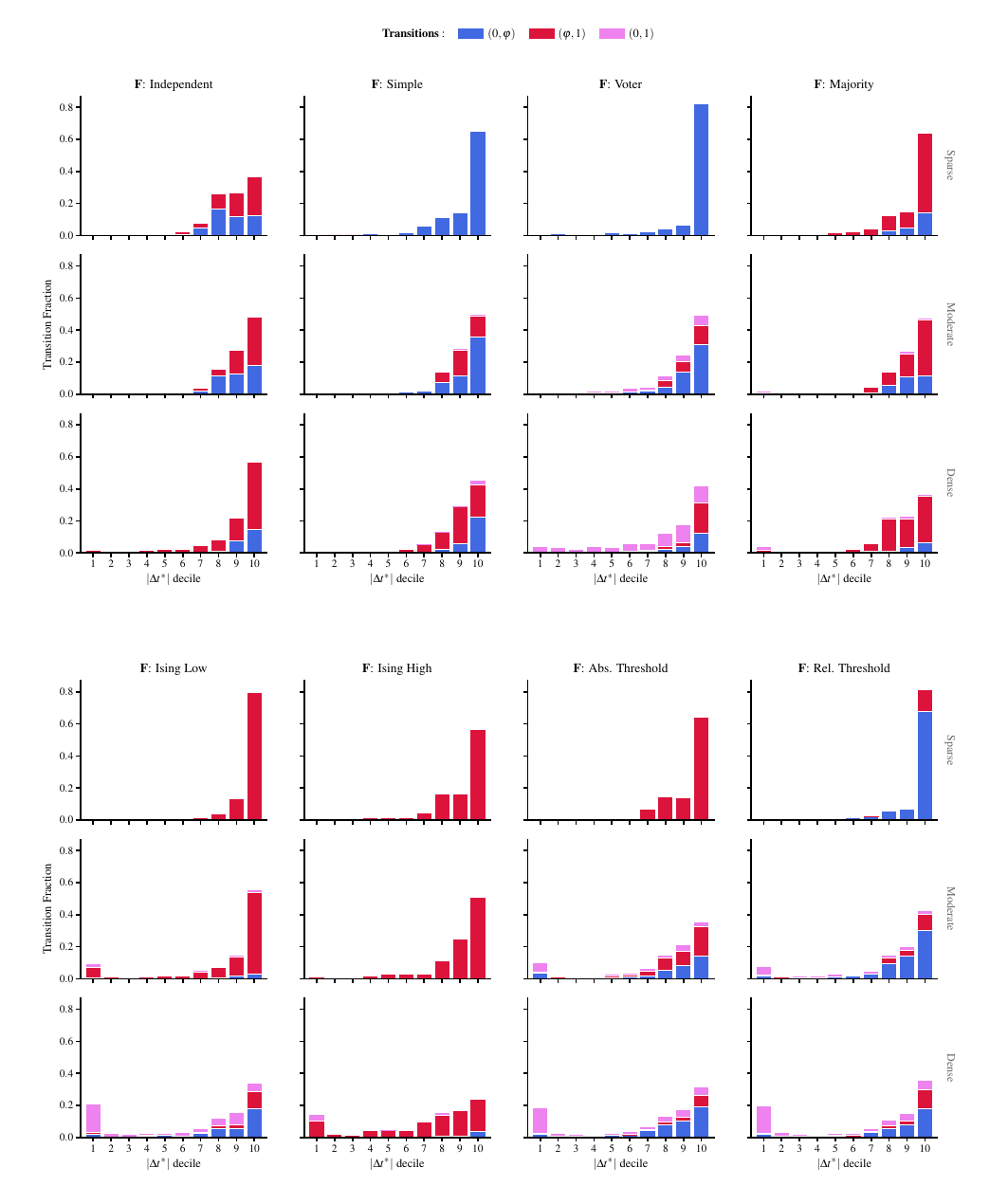}
    \caption{Fraction of state transitions $(0,\varphi)$, $(\varphi,1)$ and $(0,1)$ as a function of deciles of the change in equilibrium time $|\Delta t^*|$ (computed over all mechanisms at fixed $\langle k\rangle$), for all eight infection mechanisms. Full version of Fig.~4b in the main text.}
    \label{fig:transitions_deciles_all}
\end{figure}

Figure~\ref{fig:4}b depicts the distribution of transition types across deciles of shifts in equilibrium times $|\Delta t^*|$ for the sparse, moderate, and dense topological regimes. For all mechanisms, transitions involving mixed states concentrate in the top deciles of $|\Delta t^*|$, consistent with critical slowing down, although this signature depends on both transition type and network connectivity. Most mechanisms display a combination of outbreak and dominance transitions, but Simple, Voter and Rel.~Threshold infections predominantly display outbreaks $(0,\varphi)$ in sparse and moderate networks, whereas Independent, Majority, both Ising variants, and Abs.~Threshold (in sparse networks) predominantly display dominance transitions $(\varphi,1)$ (SI Fig.~\ref{fig:transitions_deciles_all}). This split largely follows the absorbing states allowed by each infection mechanism: when $F_{k,0} \approx 0$, extinction is absorbing and outbreaks are the natural transition, whereas spontaneous infections preclude extinction and leave dominance transitions into complete infection whenever the competing recovery vanishes at $m=k$. In contrast, switch transitions $(0,1)$ are prominent only for Voter, Threshold and Ising Low models in the moderate and dense regimes, where both absorbing states coexist. Switches often occur with little change in equilibrium time, as expected for discontinuous transitions away from spinodal points. For Threshold mechanisms they cluster at minimal temporal change. In the Voter mechanism, instead, switches are distributed broadly across $|\Delta t^*|$ deciles, consistent with initial conditions close to the separatrix of a bistable system, where trajectories linger near the unstable mixed fixed point.

Taken together, our results across infectivity, equilibrium speed, and transition signatures reveal common features of spreading mechanisms across topological regimes (Table~\ref{tab:mechanism_summary}). First, Independent, Majority, and high-temperature Ising are highly infectious and dominance-driven across network densities. They reach equilibrium rapidly in sparse and (except for Majority) moderate topologies, and undergo primarily dominance $(\varphi,1)$ transitions. Second, Simple and Voter contagion become infectious only as connectivity increases, and commonly undergo outbreak transitions in the sparse and moderate regimes. These two mechanisms differ as Simple infections reach equilibrium faster in dense networks, whereas Voter infections become slower. Third, switch-prone mechanisms include the Voter, low-temperature Ising, and Threshold models. In all cases, increasing network density generally increases the relative rate of switch $(0,1)$ transitions. As networks get denser, the local fraction $m/k$ of infected neighbours concentrates around the global density $\rho$ (with fluctuations of order $k^{-1/2}$), so that nonlinear local rules act effectively as mean-field rules on $\rho$, and bistability becomes more common.

\begin{table}[htbp]
    \centering
    \scriptsize
    \setlength{\tabcolsep}{2.5pt}
    \renewcommand{\arraystretch}{1.25}
    \caption{\textbf{Summary of common infectivity, speed, and transition types} for infection mechanisms $\mathbf{F}$ over sparse, moderate and dense topological regimes. Infectivity categories are High (Low) for mechanisms that are more likely to gain (lose) infectivity against other mechanisms, and Moderate (Mod.) for mixed results. Speed categories include Fast, Slow, and Mod., along with bimodal distributions (Bimod.) and potentially heavy-tailed $t^*$ (tail) for peaks in the highest decile. V (very) marks the most extreme cases. Transitions are outbreak (Outb.) for the form $(0, \varphi)$, dominance (Dom.) for $(\varphi,1)$ and switch (Sw.) for $(0, 1)$. When several transitions are present we rank the most common ones. Mix denotes comparable shares of all types, and (m) a mixture of outbreak and dominance transitions.}
    \label{tab:mechanism_summary}
    \begin{tabularx}{\linewidth}{@{} l *{9}{Y} @{}}
        \toprule
        & \multicolumn{3}{c}{\textbf{Infectivity}} 
        & \multicolumn{3}{c}{\textbf{Speed}} 
        & \multicolumn{3}{c}{\textbf{Transitions}} \\
        \cmidrule(lr){2-4} \cmidrule(lr){5-7} \cmidrule(lr){8-10}
        $\mathbf{F}$ 
        & \textbf{Sparse} & \textbf{Moderate} & \textbf{Dense}
        & \textbf{Sparse} & \textbf{Moderate} & \textbf{Dense}
        & \textbf{Sparse} & \textbf{Moderate} & \textbf{Dense} \\
        \midrule
        \textbf{Indep.}   & High & High & High & V Fast & Fast & Bimod. & Mix & Dom. (m) & Dom. (m) \\
        \textbf{Simple}       & V Low & Mod. & V High & Slow & Mod. & Fast & Outb. & Outb. (m) & Dom. (m) \\
        \textbf{Voter}    & Low & Mod. & High & Slow & V Slow & V Slow & Outb. & Outb./Sw. & Switch (m) \\
        \textbf{Major.}     & High & High & High & Fast & Bimod. & Bimod. & Dom. (m) & Dom. (m) & Dom. (m) \\
        \textbf{Ising-L}  & Mod. & Mod. & Low & Mod./tail & Mod./tail & Fast/tail & Dom. & Dom. & Switch (m) \\
        \textbf{Ising-H} & V High & High & Mod. & V Fast & Fast & Mod./tail & Dom. & Dom. & Dom. \\
        \textbf{Abs. Th.}   & Mod. & Low & V Low & Mod./tail & Mod./tail & Mod. & Dom. & Mix (sw) & Sw./Outb. \\
        \textbf{Rel. Th.}   & Low & V Low & V Low & Mod./tail & Mod./tail & Mod./tail & Outb. & Outb./Sw. & Sw./Outb. \\
        \bottomrule
    \end{tabularx}
\end{table}

\section{Discussion}
\label{sec:discussion}

The choice of spreading mechanism is one of the most consequential, yet often least scrutinised, assumptions in modelling dynamics on networks. Here we have explored a broad parameter space of competing binary-state dynamics, where eight archetypal mechanisms widely used in the literature (from epidemic and social contagion to voter, majority, and Ising-like interactions) act both as infection and recovery processes. Assessing how such mechanisms interact is difficult due to the size of the parameter space, the nonlinearity of transition rates, and temporal effects such as critical slowing down. By leveraging AMEs~\cite{gleeson_high-accuracy_2011,gleeson_binary-state_2013}, we obtain a coarse-grained but comprehensive description of this space, identifying broad trends in how mechanisms behave. Infectivity is modulated by topological regimes, within which infection parameters capture a substantial share of the variation in infectivity across competing recovery mechanisms. Mechanisms also display characteristic distributions of equilibrium times and transitions between macroscopic states of extinction, mixed, and full infection.

These regularities have intuitive mechanistic interpretations. The infection rate of Simple contagion, $1-(1-\theta_F)^m$, grows with the number of infected neighbours without any normalisation by degree, so that denser networks provide more infection opportunities for the same parameter value. This contrasts with mechanisms that depend on the fraction $m/k$ of infected neighbours, like voter and relative-threshold dynamics, which are less sensitive to density beyond moderate degrees, consistent with the known role of degree normalisation in threshold cascades~\cite{watts_simple_2002,gleeson_cascades_2008}. The slowness of Voter dynamics also has a natural interpretation: for exponents $\gamma$ close to one, the nonlinear voter rule is close to the linear voter model, whose average magnetisation is conserved, so the drift towards consensus is weak and relaxation is slow, as in other ordering dynamics with two symmetric absorbing states~\cite{dornic_critical_2001,al_hammal_langevin_2005,vazquez_systems_2008}. Similarly, broad aggregations may obscure differences between mechanisms. Majority dynamics amount to a topological rule plus independent transitions, so averaging over all noise values leads to Independent-like behaviour, while low noise leads to Threshold-like behaviour~\cite{de_oliveira_isotropic_1992,jedrzejewski_statistical_2019}. More broadly, our results connect with the long-standing debate on simple versus complex contagion~\cite{hodas_simple_2014,min_competing_2018,cencetti_distinguishing_2023,contreras_infection_2024,andres_distinguishing_2025}. The saturation of final-state distributions in dense networks, where local neighbourhoods become representative of the global state, is consistent with the finding that spreading mechanisms become harder to distinguish statistically in dense networks~\cite{urena-carrion_statistical_2026}. When mechanisms lead to similar macroscopic outcomes over broad parameter regions, the data they generate carry less information on the underlying microscopic rules.

For model design, our results provide a reference map of what a researcher can expect when combining mechanisms on a given topology, including which mechanisms are extinction-prone, which reach equilibrium quickly, and where in parameter space macroscopic transitions are concentrated. For parameter selection, the fact that a single infection parameter captures a substantial share of the variation in infectivity, and most of it once the recovery mechanism is fixed, suggests that coarse calibration of $\theta_F$ is often as important as the precise choice of the competing recovery mechanism. For statistical inference, a typology of mechanisms based on their macroscopic and temporal signatures can inform the choice of candidate models in model selection~\cite{peel_statistical_2022,urena-carrion_statistical_2026}, and identify regions of parameter space where observations of transients and equilibrium times are most informative. In the spirit of mechanistic modelling in computational social science~\cite{holme_mechanistic_2015,lazer_computational_2020}, such maps help to separate conclusions that depend on idealised modelling choices from those that are robust to them, complementing previous universality claims for continuous network dynamics~\cite{barzel_universality_2013,gao_universal_2016,meena_emergent_2023}.

Our approach has limitations that suggest directions for future research. Our description is coarse-grained by construction: we evaluate a discrete parameter grid, cap equilibrium times at a finite observation period, and identify equilibria with a heuristic tolerance, so critical points and long transients cannot be determined exactly. AMEs are exact only in the limit of large, uncorrelated, tree-like configuration-model networks~\cite{gleeson_binary-state_2013,gleeson_accuracy_2012}, and our analysis focuses on ER topologies. Clustering, community structure, degree heterogeneity and finite-size fluctuations may alter both final states and equilibrium times~\cite{gleeson_accuracy_2012,peralta_binary-state_2020,peralta_effect_2021}. In particular, in finite systems with absorbing states, mixed states are only metastable (quasi-stationary) and are eventually absorbed by fluctuations~\cite{hinrichsen_non-equilibrium_2000,pastor-satorras_epidemic_2015}, an effect that AMEs miss in the thermodynamic limit, also for the finite components of sparse networks below the percolation threshold. Moreover, since infection and recovery rates are bounded in $[0,1]$, equilibrium times depend on the absolute rate scale set by our parameter ranges, so comparisons of speed between mechanisms are relative to these ranges. We also assume recoveries to be symmetric to infections and both processes to be Markovian, while empirical processes may involve asymmetric, memory-dependent, or bursty dynamics~\cite{starnini_equivalence_2017,unicomb_dynamics_2021}. Extending our analysis to heterogeneous, weighted, multilayer, temporal and higher-order networks~\cite{unicomb_threshold_2018,unicomb_reentrant_2019,unicomb_dynamics_2021,iacopini_simplicial_2019}, to multistate dynamics~\cite{fennell_multistate_2019}, and to empirical spreading data~\cite{urena-carrion_statistical_2026} are natural next steps. Ultimately, systematic analyses of mechanistic models may help turn the vast catalogue of dynamics on networks from a collection of isolated case studies into a structured landscape, where the macroscopic consequences of modelling choices are known in advance.

\section*{Materials and Methods}
\subsection*{Binary-state dynamics}

In binary-state dynamics, each node $i$ has one of two states $X_i(t)\in\{0,1\}$ at time $t$, for $i\in\{1, \ldots, N\}$~\cite{gleeson_binary-state_2013,porter_dynamical_2016}. In discrete (Markovian) time, each temporal step is a state-dependent binary trial of the form (the AMEs below treat the corresponding continuous-time process, which can differ quantitatively from its discrete-time counterpart~\cite{fennell_limitations_2016})
\begin{multline}
    P[X_i(t)|X_i(t-1), \mathbf A, \mathbf F, \mathbf R]=\\
   \left[F_{k_i,m_i(t-1)}^{X_i(t)}(1-F_{k_i,m_i(t-1)})^{1-X_i(t)}\right]^{1-X_i(t-1)}\left[(1-R_{k_i,m_i(t-1)})^{X_i(t)}R_{k_i,m_i(t-1)}^{1-X_i(t)}\right]^{X_i(t-1)}.\\
    \label{eq:binary_trial}
\end{multline}
A node transitions from state $X_i(t-1)=0$ to state $X_i(t)=1$ with probability $F_{k_i,m_i(t-1)}$, or remains in the same state with probability $1-F_{k_i,m_i(t-1)}$. Alternatively, a state switch $1\rightarrow0$ occurs with probability $R_{k_i,m_i(t-1)}$. Here, the adjacency matrix $\mathbf A = \{ A_{ij} \}$ has binary edges $A_{ij} \in \{0, 1 \}$, the static degree is $k_i=\sum_jA_{ij}$, and the number of infected neighbours is $m_i(t-1)=\sum_jA_{ij}X_j(t-1)$. Since neighbours are interchangeable, all nodes in the same topological class $(k,m)$ share the same transition probabilities, which is the property exploited by the AMEs below.

For $S_{k,m}(t-1)$, the count of susceptible ($X_i=0$) nodes of degree $k$ with $m$ infected ($X_j=1$) neighbours, the random variable $Y_{k,m}(t)$ is a binomial trial describing the number of new infections. $\mathbf{S}(t-1)=\{S_{k,m}(t-1)\}$ and $\mathbf{Y}(t)=\{Y_{k,m}(t)\}$ are the overall number of susceptible nodes and new infections in the following time step, respectively. The associated binomial trial is
\begin{equation}
    P[\mathbf{Y}(t)|\mathbf{X}(t-1),\mathbf{A}, \mathbf{F}, \mathbf{R}] =
    \prod_{k,m}F_{k,m}^{Y_{k,m}(t)}(1-F_{k,m})^{S_{k,m}(t-1)-Y_{k,m}(t)}.
    \label{eq:transition}
\end{equation}
In our framework, infections and recoveries are parametrised as independent processes, conditioned on the network state at the previous step $\mathbf{X}(t-1)$. We equivalently define the statistics of the number of infected nodes $\mathbf{I}(t-1)$ and new recoveries $\mathbf{H}(t)$. Given an initial state $\mathbf X(0)$, the probability of the trajectory of system states $\mathbf X = \{ \mathbf X (t) \}$ is
\begin{equation}
  P[\mathbf{X}|\mathbf A, \mathbf F, \mathbf R, \mathbf X(0)] = \prod_{t=1}^{T} P[\mathbf{X}(t)|\mathbf{X}(t-1), \mathbf A, \mathbf F, \mathbf R].
  \label{eq:trajectory}
\end{equation}
This is the same likelihood used for model selection of spreading mechanisms in Ref.~\cite{urena-carrion_statistical_2026}.

\subsection*{Approximate Master Equations}

Approximate Master Equations (AMEs) are continuous-time approximations of stochastic binary-state dynamics on networks in the thermodynamic limit $N \to \infty$~\cite{gleeson_high-accuracy_2011,gleeson_binary-state_2013,porter_dynamical_2016}. Rather than following the full master equation over the $2^N$ microstates of the network, AMEs coarse-grain the dynamics over the same $(k,m)$ topological classes~\cite{marceau_adaptive_2010,starnini2025opinion}. They track the fractions of susceptible [$s_{k,m}(t)$] and infected [$i_{k,m}(t)$] nodes among nodes of degree $k$, normalised over degrees such that $\rho_k(t)=\sum_{m=0}^ki_{k,m}(t) = 1 - \sum_{m=0}^ks_{k,m}(t)$. Given the degree distribution $\{P_k\}$ of an uncorrelated configuration-model network, the system-level fraction of infected nodes is $\rho(t) = \sum_k P_k\rho_k(t)$. AMEs form a closed system of coupled ordinary differential equations,
\begin{equation}
    \begin{split}
        \frac{d}{dt}s_{k,m} &= -F_{k,m}s_{k,m} + R_{k,m}i_{k,m} + \beta_s, \\
        \frac{d}{dt}i_{k,m} &= -R_{k,m}i_{k,m} + F_{k,m}s_{k,m} + \beta_i,
    \end{split}
\label{eq:ames}
\end{equation}
where $F_{k,m}s_{k,m}$ approximates the expected number of new infections ($E[Y_{k,m}(t)]=F_{k,m}S_{k,m}(t-1)$ in the corresponding stochastic binary trials), and $R_{k,m}i_{k,m}$ approximates new recoveries. Terms $\beta_s$ and $\beta_i$ are nonlinear functions of $(s_{k,m},i_{k,m})$ that model transitions between topological classes, i.e.\ changes $m \to m \pm 1$ due to infections and recoveries of neighbours. Following Refs.~\cite{gleeson_high-accuracy_2011,gleeson_binary-state_2013}, these are written in terms of global rates at which edges between pairs of nodes change type (from susceptible-susceptible to susceptible-infected, from infected-infected to susceptible-infected, and vice versa), which are themselves ensemble averages of $F_{k,m}$ and $R_{k,m}$ over all classes. Neglecting correlations beyond nearest neighbours makes the system closed, with $(k_{\max}+1)(k_{\max}+2)$ equations for a maximum degree $k_{\max}$~\cite{ruan_kinetics_2015,porter_dynamical_2016}. Coarser descriptions such as the pair and heterogeneous mean-field approximations follow from further assuming binomial distributions of infected neighbours~\cite{gleeson_binary-state_2013,peralta_binary-state_2020}. AMEs are known to be highly accurate for configuration-model networks, and less so for networks with strong clustering or modularity~\cite{melnik_unreasonable_2011,gleeson_accuracy_2012}. We select $k_{\max}$ as the smallest value that accumulates at least $99.9\%$ of the cumulative degree distribution $k_{\max}=\mathrm{argmin}_k\{k|P_{\leq}(k)\geq.999\}$.

Using AMEs, we track the evolution of a model $\omega \in \Omega$ during a fixed interval $t\in[0, t_\text{max}]$, with $t_{\text{max}}=100$ the maximum observation period. We do not account for fluctuations over longer periods, and define the transient period $t^*$ as the earliest time after which the infected fraction remains within a tolerance $\epsilon$ of its later values, $t^* = \min\{t' \leq t_{\max}: |\rho(t')-\rho(t)|<\epsilon\ \forall t \in [t', t_{\max}]\}$. We fix the tolerance at $\epsilon=10^{-4}$, following Ref.~\cite{urena-carrion_statistical_2026}. Throughout the main text we refer to $t^*$ as the equilibrium time, and to $\rho = \rho(t^*)$ as the final infected fraction. We use the term equilibrium time rather than relaxation time since $t^*$ is measured with this heuristic, rather than from the asymptotic exponential decay rate towards the stationary state (i.e., the inverse of the leading nonzero eigenvalue of the linearised AMEs). Note also that `equilibrium' here denotes convergence to a stationary state, which is generally a nonequilibrium steady state: dynamics with absorbing states violate detailed balance. Final states are classified as extinction ($\rho=0$), complete infection ($\rho=1$), or mixed equilibrium ($\varphi$) otherwise by using the same tolerance $\epsilon=10^{-4}$. Close to a continuous transition, mixed states with $\varphi \lesssim \epsilon$ are thus classified as extinction, which shifts apparent thresholds by an amount of order $\epsilon$.

{\small \subsubsection*{Data and code availability}
Code to reproduce the results is available at \url{https://github.com/jurenac/binary-state-mechanisms/}.
Statistics from AME simulations are available in our repository. 

\subsubsection*{Acknowledgments}
J.U.C. and G.I. thank Giulia de Meijere for valuable suggestions. 

\subsubsection*{Author contributions}
J.U.C. and G.I. conceived, designed, and developed the study. J.U.C. derived analytical results, performed numerical simulations and computational analyses. J.U.C. and G.I. wrote the paper.

\subsubsection*{Competing interest statement}
All authors declare no competing interest.

\printbibliography
}
\newpage
\begin{center}
{\LARGE Supplementary Information for}\\[0.7cm]
{\Large \textbf{A systematic map of binary-state dynamics on networks}}\\[0.5cm]

{\large J. Ureña-Carrión$^*$, G. Iñiguez$^*$}\\[0.7cm]
{\small $^*$Corresponding author email: javier.urenacarrion@tuni.fi, gerardo.iniguez@tuni.fi}\\[1cm]
\end{center}

\addtocontents{toc}{\protect\setstretch{0.1}}
\tableofcontents

\section{Framework for binary-state dynamics}
\subsection{Stochastic model definition}
In binary-state dynamics, the state $X_i(t)\in\{0,1\}$ of each node $i$ at time $t$ is the outcome of a binary trial.
For a known underlying network structure given by an adjacency matrix $\mathbf A = \{ A_{ij} \}$ with binary edges $A_{ij} \in \{0, 1 \}$, transition probabilities are
\begin{multline}
  P[\mathbf{X}(t)|\mathbf{X}(t-1), \mathbf A, \mathbf F, \mathbf R]\\
  \begin{aligned}
    &= \prod_i\left[F_{k_i,m_i(t-1)}^{X_i(t)}(1-F_{k_i,m_i(t-1)})^{1-X_i(t)}\right]^{1-X_i(t-1)}\left[(1-R_{k_i,m_i(t-1)})^{X_i(t)}R_{k_i,m_i(t-1)}^{1-X_i(t)}\right]^{X_i(t-1)}\\
    &= \prod_{k,m}F_{k,m}^{Y_{k,m}(t)}(1-F_{k,m})^{S_{k,m}(t-1)-Y_{k,m}(t)}R_{k,m}^{H_{k,m}(t)}(1-R_{k,m})^{I_{k,m}(t-1)-H_{k,m}(t)},
    \end{aligned}
    \label{eq:trprob}
  \end{multline}
with $k_i=\sum_jA_{ij}$ and $m_i(t)=\sum_jA_{ij}X_j(t)$. Eq.~\eqref{eq:trprob} is summarised via the quantities
\begin{subequations}
\label{eq:tr_pr_cnts}
\begin{align}
  S_{k, m}(t) &= \sum_i\delta_{k,k_i}\delta_{m,m_i(t)}[1-X_i(t)],
  \label{eq:skm_cnts}\\
  I_{k, m}(t) &= \sum_i\delta_{k,k_i}\delta_{m,m_i(t)}X_i(t),
  \label{eq:ikm_cnts}\\
  Y_{k, m}(t) &= \sum_i\delta_{k,k_i}\delta_{m,m_i(t-1)}X_i(t)[1-X_i(t-1)],
  \label{eq:ykm_cnts}\\
  H_{k, m}(t) &= \sum_i\delta_{k,k_i}\delta_{m,m_i(t-1)}[1-X_i(t)]X_i(t-1),
  \label{eq:hkm_cnts}
\end{align}
\end{subequations}
which correspond to the number of susceptible and infected nodes within class $(k, m)$ at time $t$, and to the number of
transitions from susceptible to infected, and from infected to susceptible, between times $t-1$ and $t$ for nodes in class $(k, m)$ at time $t-1$.

Conditioned on an initial state $\mathbf X(0)$, the joint probability for a trajectory $\mathbf X = \{ \mathbf X (t) \}$ is then given by
\begin{equation}\label{eq:prob}
  P[\mathbf{X}|\mathbf A, \mathbf F, \mathbf R, \mathbf X(0)] = \prod_{t=1}^{T} P[\mathbf{X}(t)|\mathbf{X}(t-1), \mathbf A, \mathbf F, \mathbf R].
\end{equation}

\subsection{Description of parameter space}
Our complete parameter space $\Omega = (\mathbf F, \mathbf R, \theta_F, \theta_R, \langle k \rangle, i_0)$ allows us to examine mechanism interactions while accounting for a broad family of factors that impact dynamics. 
We examine a set of six common spreading mechanisms: Independent, Simple, Voter, Majority, Threshold and Ising. We use models including only a single parameter in order to analyse a consistent parameter space. We distinguish between high- and low-temperature Ising models ($\beta=1/10$ and $\beta=1$, respectively) and Absolute and Relative thresholds to account for different model values and functional forms, leading to eight spreading mechanisms $\mathcal{M}$, and $8\times8=64$ models of combined infection and recovery mechanisms. For each model $(\mathbf{F}, \mathbf{R})$, where $\mathbf{F}, \mathbf{R} \in \mathcal{M}$, we account for four dimensions: initial conditions $i_0$, the average degree of the underlying topology $\langle k \rangle$ for a Poissonian (ER) configuration model, and two dimensions for mechanism parameters $\theta=(\theta_F, \theta_R)$. 

Table~\ref{tab:amesetup} describes the ranges of parameter values we used in our study. We partition each of the $\theta_F$, $\theta_R$ and $i_0$ ranges into 13 discrete points, and evaluate 18 values of $\langle k \rangle$, so that the $64$ models amount to $64 \times 13^3 \times 18 = 2{,}530{,}944$ points $\omega\in\Omega$. For each point of our discretised parameter space, we numerically solve the AMEs induced by $\omega$ over the period $[0, t_{\rm max}]$ with $t_{\rm max}=100$, identify the equilibrium time $t^* = \min\{t' \leq t_{\max}: |\rho(t')-\rho(t)|<\epsilon\ \forall t \in [t', t_{\max}]\}$ with $\epsilon=10^{-4}$, and record $t^*$ and $\rho(t^*)$. The maximum degree $k_{\max}$ is the smallest degree with $P_{\leq}(k_{\max}) \geq 0.999$. Although the mechanism symmetry ($R_{k,m}=F_{k,k-m}$) could reduce the number of model combinations to evaluate, we evaluate all models as a quality check for our implementation: results are symmetric with respect to node states, i.e., $\rho$ for the model $(\mathbf F, \mathbf R)$ matches $1-\rho$ for the model $(\mathbf R, \mathbf F)$ (see Sec.~\ref{subsec:infectivity}).

\begin{table}[ht]
\centering
\begin{tabular}{c|ccc}
\textbf{Category}           & \textbf{Subcategory} & \textbf{Parameter}    & \textbf{Values}             \\ \hline
\multirow{3}{*}{}  
    Topology & Sparse & $\langle k\rangle$   & $0.5, 0.75, 0.95, 1, 1.05, 1.25, 1.5$    \\
    Topology & Moderate & $\langle k\rangle$   & $1.75, 2, 3, 5, 8$    \\
    Topology & Dense & $\langle k\rangle$   & $10, 13, 17, 22, 28, 34$    \\
Initial Conditions  &  & $i_0$ & $[0.001, 0.999]$  \\ \hline
\multirow{6}{*}{Mechanisms} 
    & Independent & $r$ & $[0.001, 0.999]$ \\
    & Voter  & $\gamma$ & $[1.1, 1.9]$ \\
    & Majority & $q$ & $[0, 1]$ \\
    & Simple & $d$ & $[0.001, 1]$ \\
    & Ising (both) & $J$& $[-2.25, 2.25]$ \\
    & Threshold (both) & $h$ & $[0, 1]$ \\ \hline
\multirow{4}{*}{Fixed values}
    & Sigmoid slope & $\alpha$ & $50$ \\
    & Inverse temperature & $\beta$ & $1$ (Ising Low), $1/10$ (Ising High) \\
    & Observation period & $t_{\max}$ & $100$ \\
    & Tolerance & $\epsilon$ & $10^{-4}$ \\ \hline
\end{tabular}
\caption{Range of parameter values we analyse in our framework. Each range of $\theta_F$, $\theta_R$ and $i_0$ is divided into 13 points. Sparse, moderate and dense rows define the topological regimes used throughout.}
\label{tab:amesetup}
\end{table}

\subsection{Phase diagrams for model combinations}

\begin{figure}
    \centering
    \includegraphics[width=0.98\linewidth]{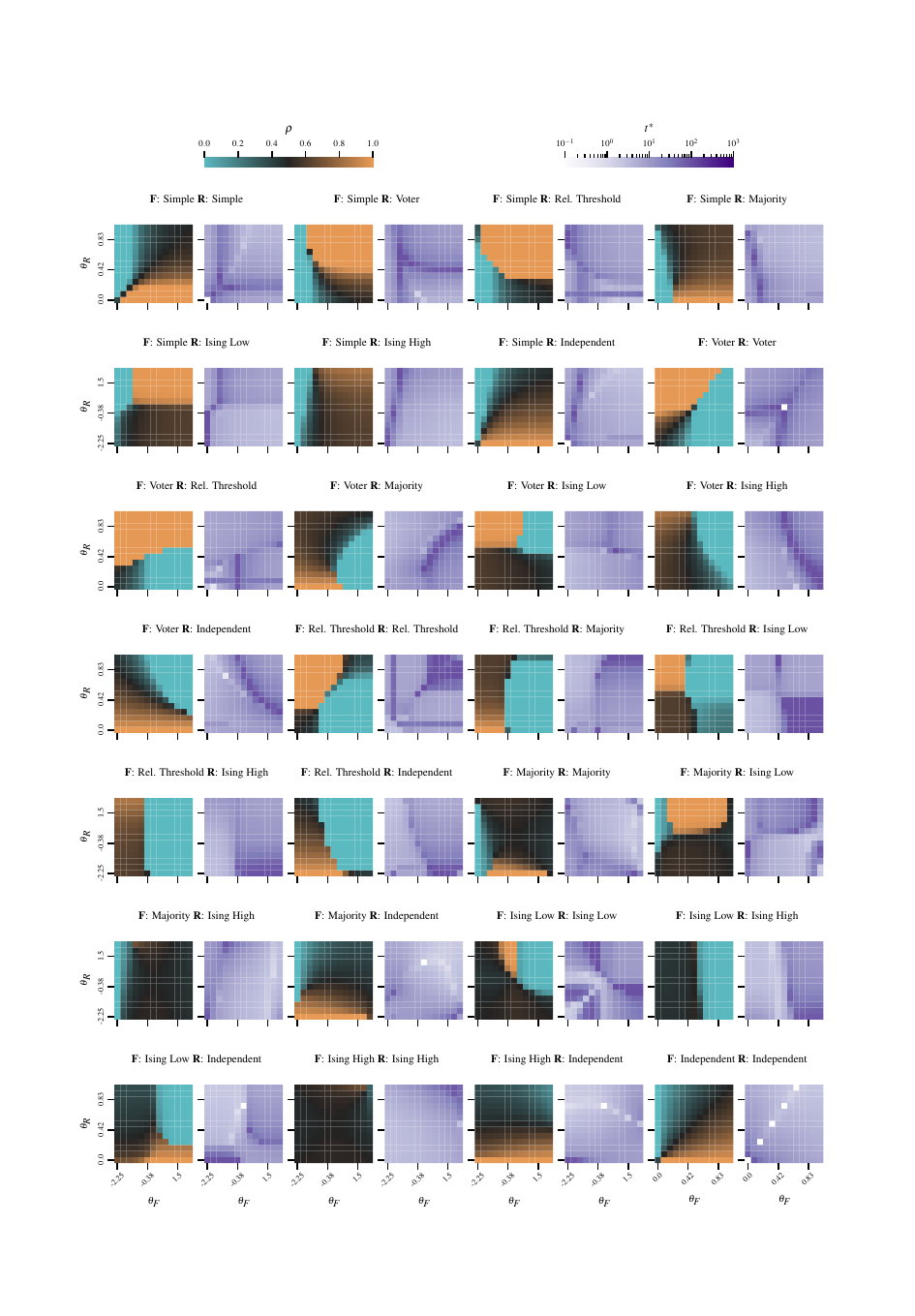}
    \caption{Phase diagrams and equilibrium times for 28 competing mechanism configurations. Each panel pair displays (left) the final infected fraction $\rho$ and (right) the corresponding equilibrium time $t^*$ as a function of the infection parameter $\theta_F$ and recovery parameter $\theta_R$. Colour scales for $\rho$ and $t^*$ are provided at the top.
    }
    \label{fig:phase_space}
\end{figure}

As an initial result, we showcase the range of equilibrium states $\rho(t^*)$ and times $t^*$ for 28 model combinations (Fig.~\ref{fig:phase_space}). Since mechanisms are symmetric ($R_{k,m}=F_{k,k-m}$), the model $(\mathbf R, \mathbf F)$ follows from $(\mathbf F, \mathbf R)$ by the mapping $\rho \to 1-\rho$, so we only show one model of each of the $8 \times 7/2 = 28$ pairs of distinct mechanisms.

\newpage
\section{Additional results: Topological regimes characterise infection rates}
\subsection{Infectivity of competing spreading mechanisms}
\label{subsec:infectivity}
\begin{figure}[h]
    \centering
    \includegraphics[width=0.98\linewidth]{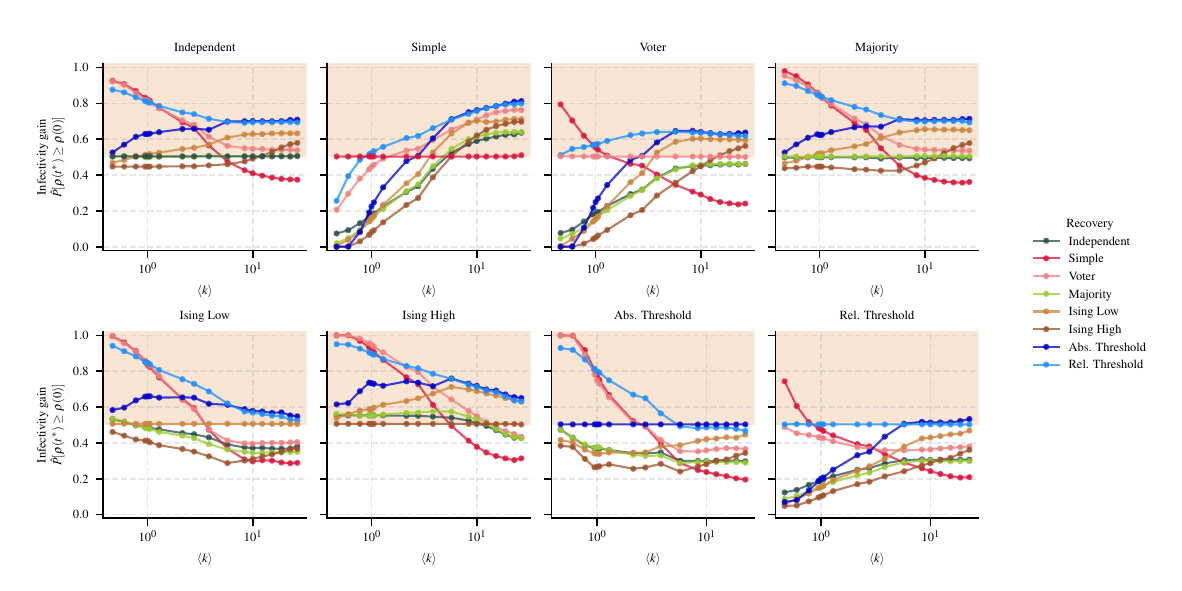}
    \caption{Probability that a spreading mechanism increases its initial infectivity. Each panel corresponds to a specific primary infection mechanism, and recovery mechanisms (lines). Within each panel, the infectivity gain is plotted as a function of the network average degree, $\langle k \rangle$.}
    \label{fig:infectiousness}
\end{figure}

We analyse the gain in infectivity across our generalised framework of competing spreading mechanisms. Figure~\ref{fig:infectiousness} depicts the infectivity gain $\hat{P}[\rho(t^*) \geq \rho(0)]$, i.e., the estimated probability that the final infected fraction is at least the initial one. Simple infections generally exhibit a higher infectivity gain than all other mechanisms as the network becomes denser. Self-pairings ($\mathbf F=\mathbf R$) lie at $\hat{P}=0.5$ for all mechanisms, as expected from the symmetry between states 0 and 1.

\subsection{Effect of initial conditions and network density on final states}

\begin{figure}
    \centering
    \includegraphics[width=0.6\linewidth]{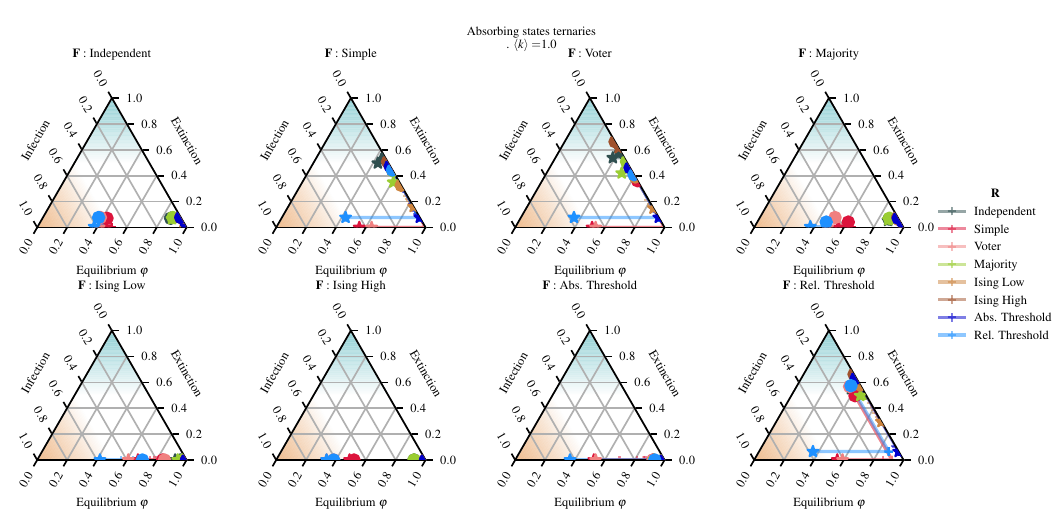}
    \includegraphics[width=0.6\linewidth]{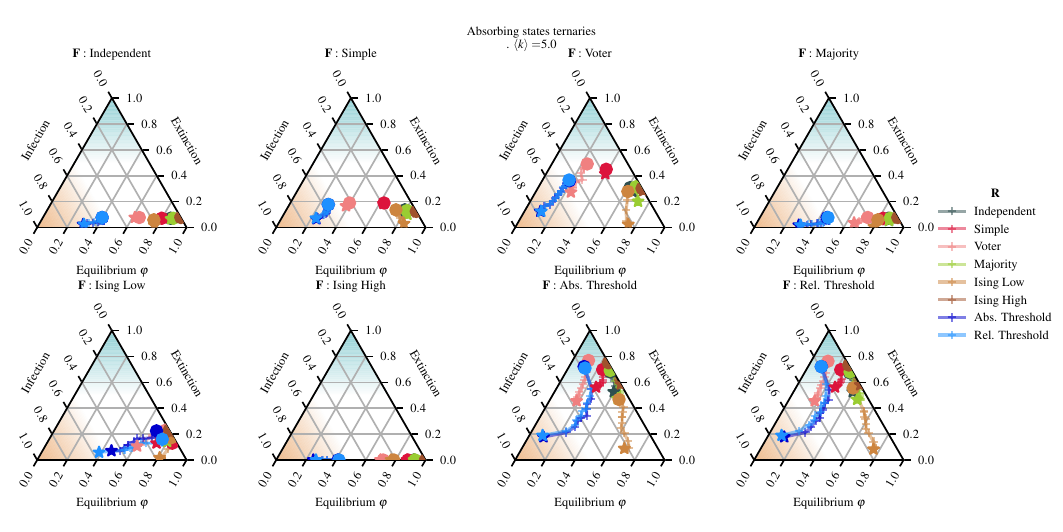}
    \includegraphics[width=0.6\linewidth]{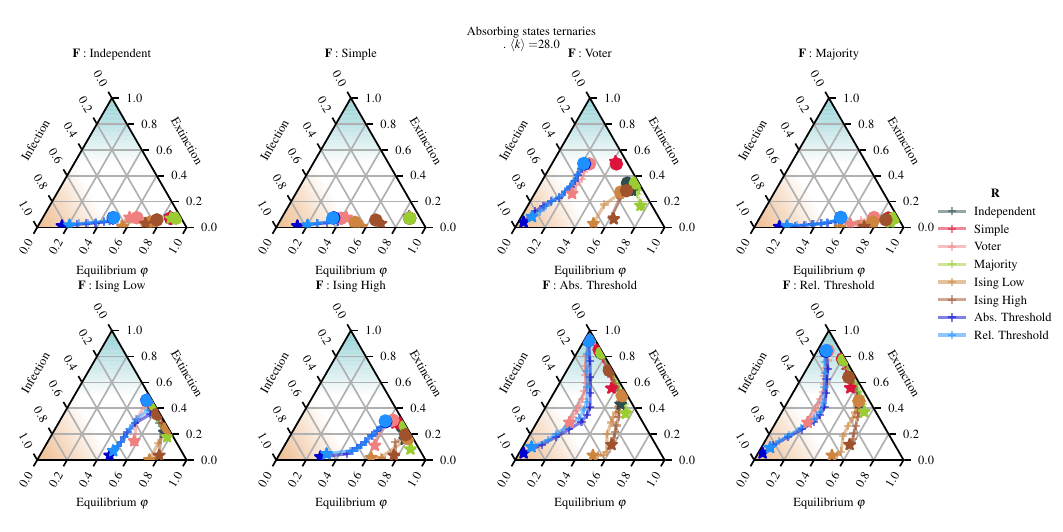}
    \caption{Ternary plots of final states when varying initial conditions and network density. Each ternary plot depicts, for an infection mechanism (subplot) and each recovery mechanism (colours), the fraction of parameter configurations $(\theta_F, \theta_R)$ leading to complete infection ($\rho \geq 1-\epsilon$), extinction ($\rho \leq \epsilon$), or a mixed state, when going from $i_0=0.001$ (dot) to $i_0=0.999$ (star). The orange gradient depicts a region of larger infectivity, and the blue gradient a region of larger extinction. Each pair of two rows depicts the ternary plot for a given network topology, $\langle k \rangle=1$ (rows 1, 2), $\langle k \rangle=5$ (rows 3, 4), $\langle k \rangle=28$ (rows 5, 6).}
    \label{fig:ternary}
\end{figure}

Using ternary plots to characterise the distribution of final states as in the main text, in Figure~\ref{fig:ternary} we depict changes in the distribution of final states when varying initial conditions and network density.

\newpage
\section{Additional results: Infection parameters capture global trends}
\subsection{Average and standard deviation of infectivity}
\begin{figure}[h]
    \centering
    \includegraphics[width=0.99\linewidth]{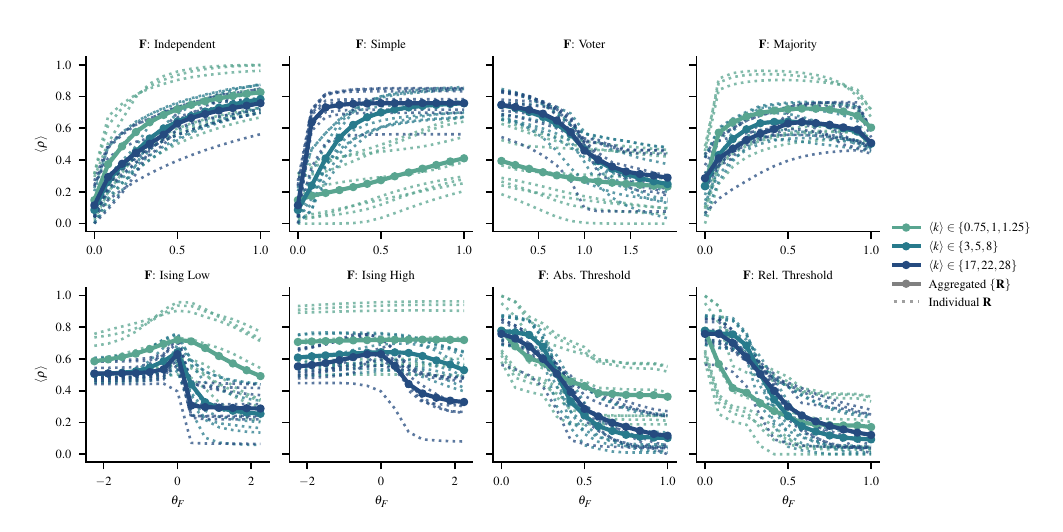}
    \includegraphics[width=0.99\linewidth]{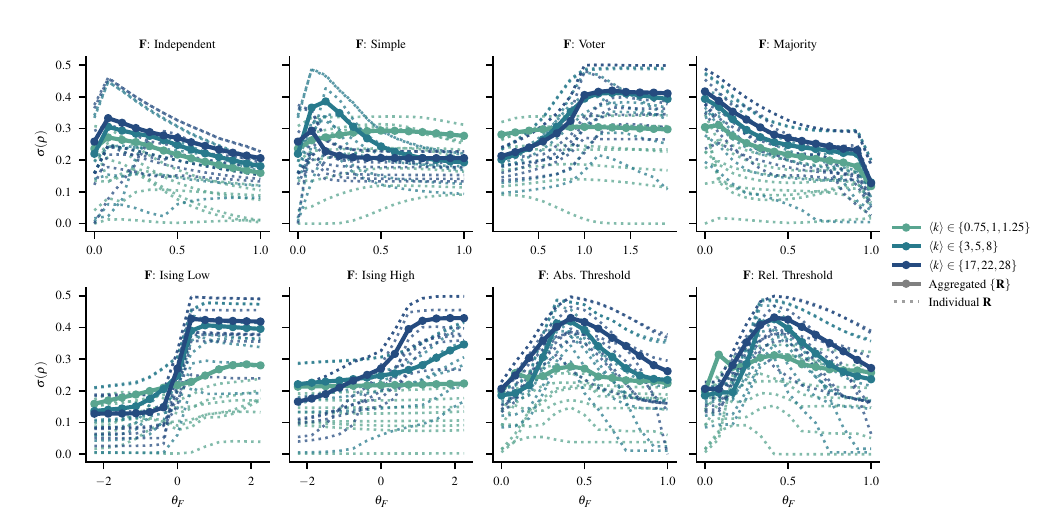}
    \caption{Role of infection parameter $\theta_F$ on equilibrium state $\rho$ aggregated over initial conditions and recovery parameters, and coloured by degree groups. For all mechanisms we depict \textit{(top rows)} the average $\langle \rho \rangle$, for (bold line) all recovery mechanisms $\mathbf{R}$ and (dotted lines) individual mechanisms. (\textit{Bottom rows)} Standard deviation of the infectivity $\sigma(\rho)$ using the same nomenclature.}
    \label{fig:theta_f}
\end{figure}

\subsection{Variance explained and parameter ratios}
\begin{figure}
    \centering
    \includegraphics[width=0.85\linewidth]{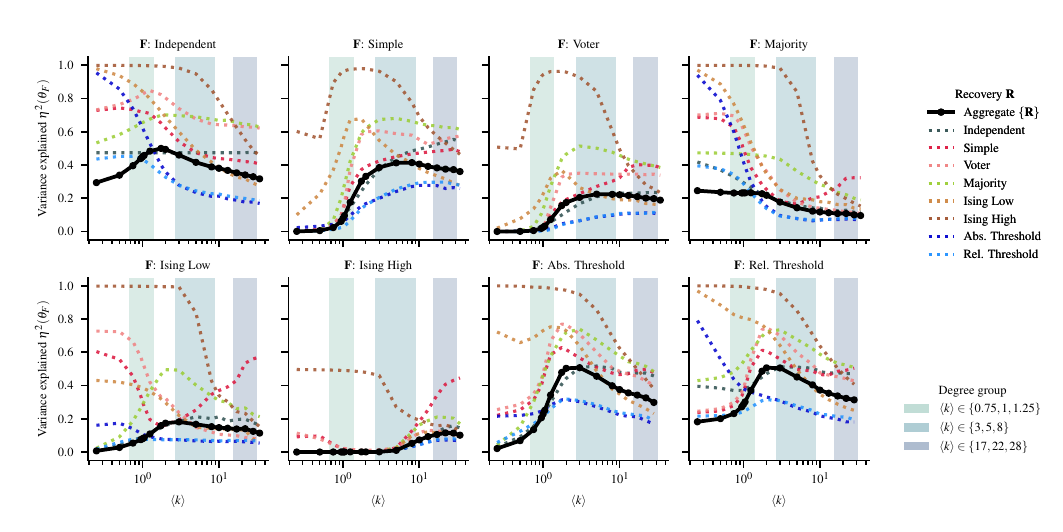}
    \includegraphics[width=0.85\linewidth]{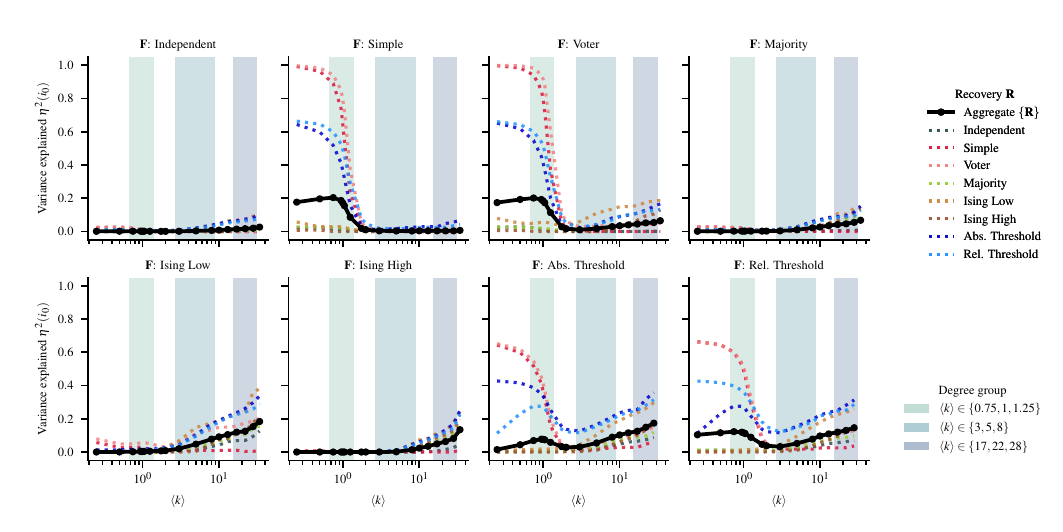}
    \caption{Variance of $\rho$ explained by the infection parameter (\textit{top}) $\eta^2(\theta_F)$ and initial conditions (\textit{bottom}) $\eta^2(i_0)$ for (\textit{x-axis}) average degree $\langle k \rangle$ for (bold line) the aggregate of recovery mechanisms $\{\mathbf{R}\}$, and (dashed lines) individual $\mathbf{R}$. Shaded regions depict the degree groups analysed in Fig.~\ref{fig:theta_f}. Initial conditions generally explain a small fraction of the variance.}
    \label{fig:goodness_fit_thetaf}
\end{figure}

\begin{figure}
    \centering
    \includegraphics[width=0.85\linewidth]{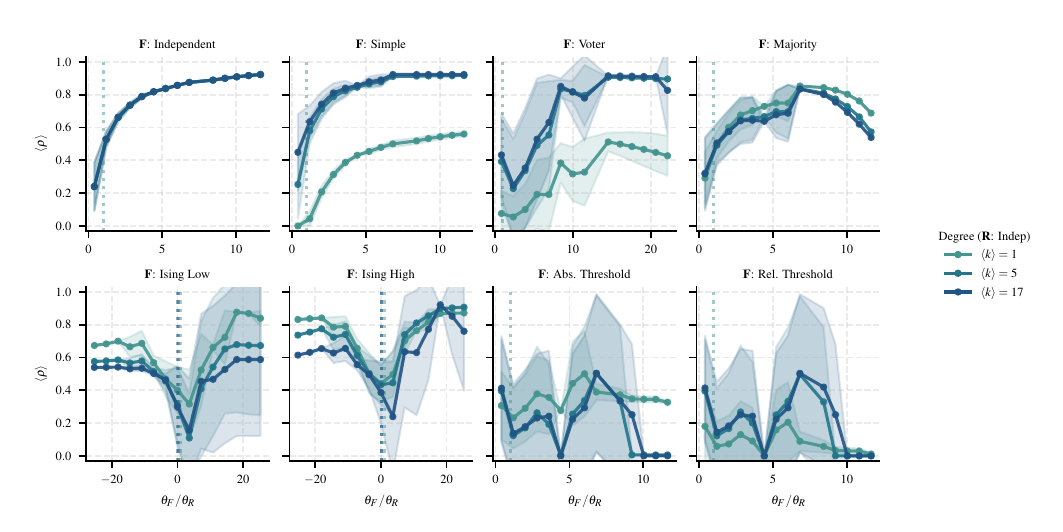}
    \caption{Parameter ratios $\theta_F/\theta_R$ for independent recoveries $\theta_R=r$ for three different average degrees $\langle k \rangle=1,5,17$. Shaded regions depict the standard deviation $\sigma(\rho)$. As opposed to the main text, the x-axis is not on logarithmic scale.}
    \label{fig:infection_rate}
\end{figure}

\newpage
\section{Additional results: Mechanisms display characteristic state transitions in time}

\subsection{Changes induced by parameter shifts}

We assess changes induced by discrete changes $\Delta\theta_F = \theta_F-\theta_F^{'}$ between two adjacent grid points $\theta_F$ and $\theta_F^{'}$. We compute $\Delta \rho(\Delta\theta_F)= \rho(\theta_F) - \rho(\theta_F^{'})$, and use absolute values since not all mechanisms share a directionality (e.g., Ising depends on both the sign and magnitude of $\theta_F$). These results are thus contingent on the specified parameter ranges and their discretisation, which particularly affects the Ising and Voter mechanisms that do not have a bounded domain $[0,1]$. For the Independent and Simple mechanisms, between 20--40\% of adjacent transitions do not induce a change in $\rho$, depending on degree. Threshold mechanisms display the largest heterogeneity in transitions: although around $60\%$ of the time changes in $\theta_F$ do not lead to changes in $\rho$, smaller changes are rare. Even if mechanisms display a wide array of infectivities $\rho$, the bulk of transitions consists of relatively small changes, with only around $20\%$ of recorded transitions leading to $\Delta\rho \geq 0.1$ across mechanisms. As an example, the epidemic threshold, a transition of the form $(0, \varphi)$, leads to relatively smooth changes where $\varphi$ is positive but close to zero. 

\begin{figure}[h]
    \centering
    \includegraphics[width=0.85\linewidth]{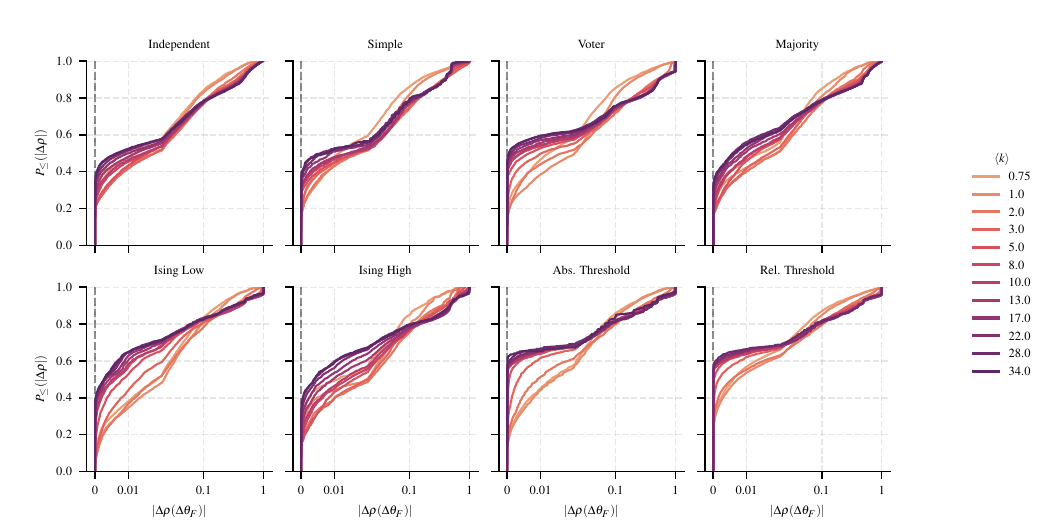}
    \includegraphics[width=0.85\linewidth]{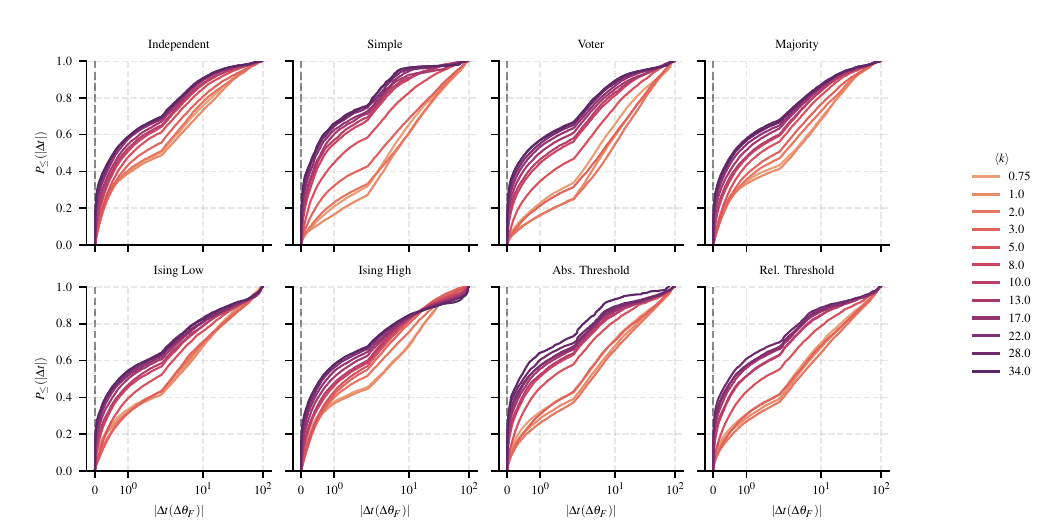}
    \caption{Cumulative distribution of infectivity (\textit{top}) and equilibrium time (\textit{bottom}) changes, $|\Delta \rho|$ and $|\Delta t^*|$, induced by adjacent changes in the infection parameter $\theta_F$, coloured by $\langle k \rangle$.}
    \label{fig:shift_thetaf}
\end{figure}

\begin{figure}[h]
    \centering
    \includegraphics[width=0.85\linewidth]{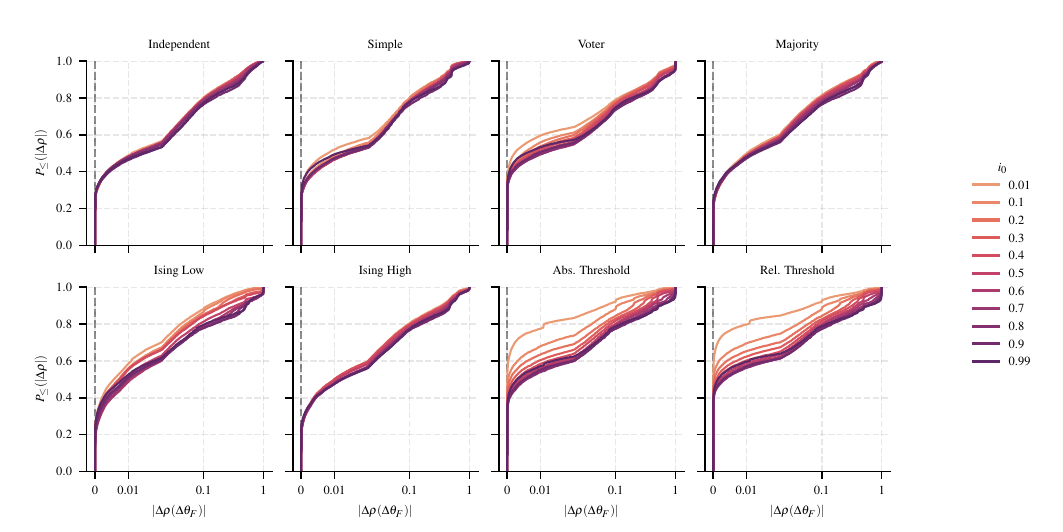}
    \caption{Cumulative distribution of infectivity changes $|\Delta \rho|$ induced by adjacent changes in the infection parameter $\theta_F$, coloured by the initial condition $i_0$.}
    \label{fig:shift_i0}
\end{figure}

\clearpage
\subsection{Temporal state transitions}

\end{document}